\documentclass[aps,pre,reprint,amsmath,amssymb,nofootinbib]{revtex4-2}
\usepackage{graphicx}
\usepackage[export]{adjustbox}
\usepackage{bm}
\usepackage{longtable,booktabs,array}
\usepackage{calc}
\usepackage[colorlinks=true,citecolor=blue,linkcolor=blue,urlcolor=blue]{hyperref}

\makeatletter\let\auto@bib@innerbib\@empty\makeatother
\newcommand{\tablefit}{\small}
\begin{document}
\title{The Hidden Memory of Misinformation: Classical Dynamics and Quantum Annealing of Disordered Ising Networks}
\author{Natalia Romero}
\email{nromero@fau.edu}
\affiliation{Machine Perception and Cognitive Robotics Laboratory, Florida Atlantic University\\Natural and Artificial Intelligence Institute}
\begin{abstract}
Misinformation often keeps shaping beliefs after it has been retracted, the continued influence effect. That a temporary field can leave a disordered Ising system in a different metastable state is established hysteresis physics; we ask how much memory it leaves, where that memory is stored, and whether a correction removes it. We study a random-field, random-bond Ising model of political polarisation with survey-calibrated individual convictions and phenomenological social interactions (\(N=90\) voters on degree-capped networks, a fraction \(\alpha\) of antagonistic ties) in zero-temperature dynamics and on a D-Wave quantum annealer. In pre-registered simulations, the persistent share of a retracted field rises with network density and falls with conviction strength and with \(\alpha\). Post hoc controls show that weaker net reinforcement is sufficient to explain the effect of antagonistic ties, which lower the memory a retraction leaves in the average opinion while raising the rearrangement that a later correction leaves hidden from it. A modest counter-field brings the average opinion back while it is applied, but not the population: after its release 7--12\% of voters are in a different state, and about 3\% of the population is rearranged invisibly to the average. Hardware hysteresis loops lie well above a measured noise floor. In a pre-registered reversal-and-retraction experiment on the denser networks, zero-temperature dynamics store the memory mainly in the average opinion and the hardware in individual leans, because it does not relax into a consensus. A frozen classical rotor model reproduces this (post hoc), so finite-rate classical dynamics suffice, although it underestimates the hardware loop areas in a pre-registered test.
\end{abstract}
\maketitle

\section{Introduction}\label{introduction}

Hysteresis in a disordered system under a slowly swept external field --- whether collective opinion flips smoothly or snaps and locks in --- is a classical question in the physics of disordered magnets \cite{ref1}, with a direct, empirically-motivated translation into collective social dynamics: Michard \& Bouchaud \cite{ref2} model abrupt swings in birth rates, phone adoption, and applause as RFIM hysteresis, and find empirical support for the theory's predicted scaling of swing speed versus width. Below a critical disorder-to-coupling ratio, the model's hysteresis loop has a macroscopic jump (an ``infinite avalanche'' in the zero-temperature limit); above it, the response is smooth. Whether a programmable quantum annealer --- used not as an optimiser searching for a single best answer, but as a physical simulator whose own analog dynamics realise the model directly --- can measure this transition has recently been demonstrated on D-Wave hardware for synthetic ferromagnetic and random-bond (\(\pm J\)) models with a \emph{uniform} applied field (Pelofske, Barrows, Sathe \& Nisoli \cite{ref3}), using the solver's \texttt{h\_gain\_\allowbreak schedule} parameter to sweep the field within a single anneal. The same group has since measured hysteresis of uniform antiferromagnets on four D-Wave processors \cite{ref4} and explained the memory effects through quantum transitions \cite{ref27}. We found no hardware test of a \emph{random}-field hysteresis model, and none in a social-science application (literature search of December 2026).

The same question arises in research on misinformation. A retracted claim keeps influencing later reasoning, the \emph{continued influence effect} \cite{ref23,ref24,ref25}. Meta-analyses find that corrections reduce misinformation's effect but do not remove it: the residual effect after correction is small but nonzero across 32 studies of continued influence (\(r=-0.05\)) \cite{ref32}, persistence is large in a meta-analysis of debunking \cite{ref31}, and the average correction effect for science-relevant misinformation is not significant \cite{ref33}. These are individual-level effect sizes; the persistence \(P\) measured here is a population-level quantity and is not directly comparable with them. A recent review of the statistical physics of news, rumours and opinions \cite{ref21} treats this persistence as an open modeling problem. It describes it as history dependence ``reflecting non-Markovian dynamics and hysteresis'', relates it to ``random-field Ising models with frustration and glassy dynamics'', and expects it to need non-Markovian memory kernels or multi-compartment models. In the zero-temperature RFIM no kernel is needed: the memory is carried by metastable states, and a field that is switched on and then off can leave the population somewhere other than where it started. That this happens is not new; it follows from the hysteresis physics of the model \cite{ref1} and its application to collective social behaviour \cite{ref2}. External fields also produce hysteresis in kinetic-exchange opinion models \cite{refFreitas}, and a concurrent study finds a metastable misinformation state that survives a corrective field on a ring with strong imitation \cite{refNiu}. In reversible bootstrap percolation, removing every source of fake news can fail to reverse the beliefs a population formed under them, with the hysteresis of a discontinuous transition \cite{refDiMuro}, and models of epistemic networks show that the effect of a retraction depends on the network over which it spreads \cite{refLaCroix}. We extend this perspective by distinguishing the persistence of the average opinion from the recovery of the microscopic configuration in a disordered Ising network. What we add is how much memory is left as a function of network density, conviction strength and antagonistic ties, in which observable it is stored (the average opinion or the pattern of individual leans), whether a correction recovers it, and how a change of dynamics, from zero-temperature single-spin flips to the annealer's, moves the memory from one observable to the other. Here we measure that leftover shift directly (\S\ref{results-cie}), together with what it depends on, the correction it takes to undo it and how it decays at finite temperature. A random-field Ising model has already been fitted to cascade data on Telegram, Twitter and Weibo \cite{ref22}, which supports using this model family for information spreading.

On the hardware side we use the same social Ising model of political polarisation, with survey-calibrated convictions and phenomenological couplings, studied in two companion papers \cite{ref8,ref9} and in a hardware study of its ground-state sampling \cite{ref10}. A related election model with random fields has been calibrated against real outcomes by Korbel, Dahdoul \& Thurner \cite{ref11}. We first compute two classical predictions for this model's random-field hysteresis, mean-field self-consistency and exact zero-temperature avalanche dynamics, on the design the literature's protocol most directly supports: a uniform ``campaign'' field swept at fixed conviction strength. The hardware protocol sweeps the conviction strength itself, so we also compute both predictions on that axis and compare the hardware with them directly. The annealer is used as a programmable simulator of a fixed Hamiltonian, as in earlier studies of phase transitions and critical dynamics on these devices \cite{ref17,ref18}.

\section{Model and hardware}\label{model-and-hardware}

\textbf{Model.} The parent application is a social Ising spin-glass model of political polarisation, \(H(s) = -\sum_i h_i s_i - \sum_{(i,j)} J_{ij} s_i s_j\) (physics convention), with voters as spins on a degree-capped Barab\'asi--Albert network (nominal mean degree \(2m\) at attachment parameter \(m\), capped at degree 20 to match the Zephyr topology's own coupling limit; degree-cap pruning reduces the \emph{realised} mean degree below \(2m\), most severely at \(m=10\) where it measures 12.37, not the nominal 20). Individual field \(h_i\) is calibrated to ANES 2020 survey psychometrics (seven tiers by partisan strength, \(\pm1.729\) to 0 in the reference scale, with a 1.30\(\times\) multiplier applied to a random 10\% ``angry'' subsample); social coupling magnitude \(|J_{ij}|\) follows a \emph{stylised} four-tier ordering by social proximity (household 0.55, neighbour 0.40, online close friend 0.25, weak tie 0.10), informed by, but not a direct quantitative calibration against, tie-strength and social-influence literature; A fraction \(\alpha\) of ties is antagonistic (``contrarian,'' antiferromagnetic), with signs placed independently at random on the edges (i.i.d.\ Bernoulli(\(\alpha\))), not by party; \(\alpha=0.20\) in the hysteresis and hardware experiments, and \S\ref{results-cie} varies it from 0 to 0.5. With both random fields and random-sign couplings, the model is a random-field, random-bond Ising model. The fields are survey-calibrated; the coupling magnitudes and \(\alpha\) are assigned phenomenologically. \(r_h\) is an explicit global multiplier on the raw field scale; \(r_h=1\) is the raw empirical scale, and is itself the swept quantity in the hardware protocol below (\S\ref{results-3-4}). The model belongs to the family of Ising-type descriptions of social and political systems developed by Galam: contrarian agents as the social analogue of antiferromagnetic bonds \cite{ref13}, and a bimodal-coalition model that already combines individual tendencies (local fields) with signed alliance couplings \cite{ref14,ref15}. Its calibration and statistical mechanics are the subject of two companion papers \cite{ref8,ref9}. A recent review of statistical-physics approaches to opinion dynamics \cite{ref21} names non-Markovian hysteresis of this kind, the ``continued influence effect'' of misinformation research, as an open modeling challenge; \S\ref{results-cie} measures it in this model, and \S\ref{results-hwqh} and \S\ref{results-hwret} on the hardware.

\textbf{Hardware.} All QPU submissions used the D-Wave \texttt{Advantage2\_system1} processor (Zephyr topology) through the Leap Solver API. Stage 1, Stage 2 and the follow-up ran in October 2026 on a working graph of 4575 active qubits and 41,474 active couplers, as returned by the solver at the time; the pause-duration test (2026-12-25) and the retraction experiment (2026-12-27) ran on a later working graph (4547 qubits, 40,938 couplers; \S\ref{methods}). Other properties, unchanged between the two: default anneal time 20\(\mu\)s (range 0.5--2000\(\mu\)s), \(h_\text{range}=[-6.0, 6.0]\), \(j_\text{range}=[-1.0, 1.0]\), \texttt{h\_gain\_\allowbreak schedule} range \([-1,1]\) (up to 20 schedule points; this parameter can only \emph{scale down} a programmed field, never amplify it), \texttt{anneal\_schedule} up to 12 points. Minor-embedding used \texttt{minorminer.find\_embedding()} against this live hardware graph; sampling used \texttt{dwave.system.FixedEmbeddingComposite}. Solver sign convention was converted via \(h'=-h\), \(J'=-J\), verified against a standing sign-convention test suite run before every reported result (identical convention and test suite to the companion hardness study and both companion papers).

\section{Results}\label{results}

\subsection{Classical predictions: a uniform field swept at fixed conviction strength}\label{results-3-1}

The literature's own hysteresis protocol \cite{ref3} and the two classical theories we use (mean-field self-consistency; zero-temperature avalanche dynamics \cite{ref1}) are naturally suited to sweeping a uniform ``campaign'' field \(H\) added on top of a \emph{fixed} conviction-strength multiplier \(r_h\) --- not sweeping \(r_h\) itself. We compute both predictions on this axis first, as the baseline the literature already supports.

\begin{figure*}[tp]
\includegraphics[width=\linewidth]{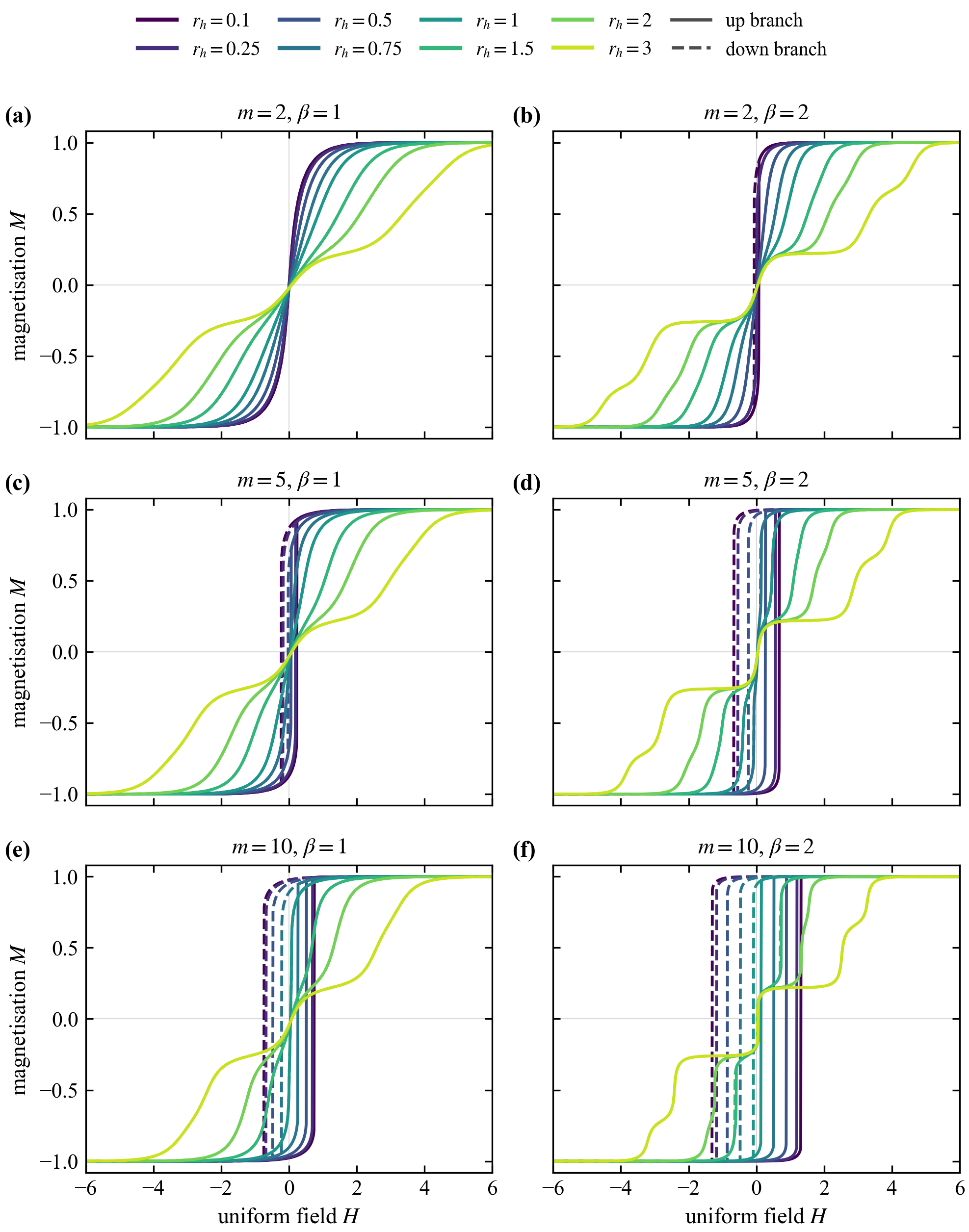}
\caption{Mean-field random-field hysteresis loops by density (rows, \(m=2\), 5, 10) and inverse temperature (columns, \(\beta=1\), 2); colour gives \(r_h\); solid, up branch; dashed, down branch.}
\label{fig:meanfield}
\end{figure*}

\textbf{Mean-field} (\(m = \mathbb{E}_\text{pop}[\tanh(\beta(r_h h_i + H + J_\text{eff}(\alpha) m))]\), \(J_\text{eff} = \langle k\rangle\langle|J|\rangle(1-2\alpha)\), sweeping \(H\in[-6,6]\) at fixed \(r_h\), quasistatic damped-fixed-point continuation): at \(\beta=1\), no hysteresis loop at \(m=2\); loops appear at \(m=5\) for \(r_h\leq0.5\) (gone by 0.75) and at \(m=10\) for \(r_h\leq0.75\) (gone by 1.0) --- the model's own empirical calibration point (\(m=10\), \(r_h\approx1\)) sits almost exactly on this boundary. At \(\beta=2\) the boundary shifts to larger \(r_h\) (Fig.~\ref{fig:meanfield}).

\textbf{Zero-temperature avalanches} (exact single-spin-flip Sethna dynamics on the actual calibrated networks, 30 realisations/cell): system-spanning avalanches (\(>N/2\) spins) never occur at \(m=2\); occur in 50--80\% of realisations at \(m=5\) for \(r_h\leq0.5\); occur in 53--97\% at \(m=10\) for \(r_h\leq1.0\). Loop area is ordered \(m=10>5>2\) at every \(r_h\) tested.

\begin{figure*}[tp]
\includegraphics[width=\linewidth]{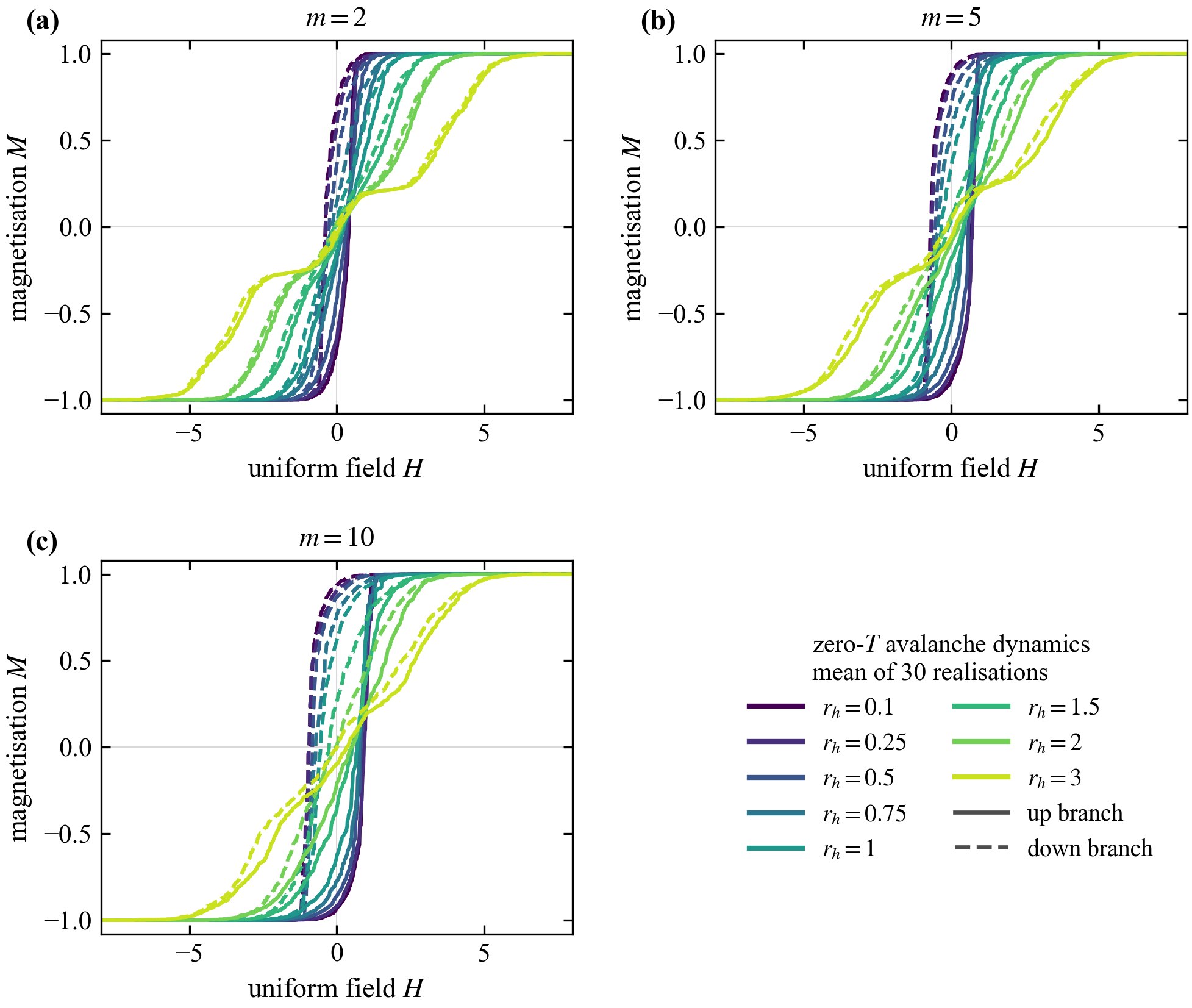}
\caption{Zero-temperature avalanche hysteresis loops at \(m=2\), 5 and 10, mean of 30 realisations per cell; colour gives \(r_h\); solid, up branch; dashed, down branch.}
\label{fig:zeroT}
\end{figure*}

\textbf{Magnetisation plateaus.} At large \(r_h\) the loops in Fig.~\ref{fig:zeroT} develop intermediate magnetisation plateaus, most clearly at \(m=2\) and \(r_h=3\). They follow from the tiered distribution of convictions: 37\% of voters lean positive, 24\% are near-neutral (\(|h_i|\le0.1\)) and 39\% lean negative, and no conviction lies between \(|h_i|=0.1\) and 1.114. When fields dominate couplings the three groups switch at well-separated values of \(H\). On the up branch, voters whose convictions favour the field's direction switch first (near \(H=-r_hh_i<0\)), the near-neutral voters around \(H=0\), and voters with opposing convictions only once \(H\) exceeds their conviction. The plateau heights expected from the tier shares, \(M=-1+2(0.37)=-0.26\) and \(-0.26+2(0.24)=+0.22\), match the loops at \(m=2\), \(r_h=3\) (\(-0.26\) and \(+0.21\) at \(H=\mp1.5\)). In social terms, a campaign of growing strength first consolidates the voters already leaning its way, then the near-neutral voters, and then has little further effect until it is strong enough to overcome opposing convictions. The plateaus soften with density, because couplings smooth the switching: \(r_h=3\) is about 7, 4 and 2.8 times the field--coupling crossover \(r_h^*\) at \(m=2\), 5 and 10 (see the zero-temperature anchor below). They belong to the conviction-dominated regime, well above the empirical calibration point (\(r_h\approx1\)). The gap between the branches is small there (loop area 0.24 at \(m=2\), \(r_h=3\), against 0.49 at \(r_h=1\)), so the plateaus are distinct from the avalanche-driven lock-in at small \(r_h\) and do not carry the continued influence of \S\ref{results-cie}.

Both classical predictions agree on the qualitative picture: hysteresis strengthens with density, and the model's own empirical calibration point sits close to the classical abrupt/smooth boundary rather than deep in either regime.

\textbf{Zero-temperature anchor.} The avalanche boundary can be placed against an exact, independent zero-temperature quantity: the crossover \(r_h^*\) at which the field carries half of the exact ground-state energy, computed for these networks in the companion statistical-physics paper \cite{ref9} (\(N=90\), \(\alpha=0.2\): \(r_h^*=0.42\), \(0.75\), \(1.07\) at \(m=2\), \(5\), \(10\); certified exact ground states). System-spanning avalanches survive up to about \(r_h^*\) and vanish by \(\approx1.4\,r_h^*\): at \(m=10\) they occur in 53\% of realisations at \(r_h=1.0\) and in none at \(1.5\); at \(m=5\) in 50\% at \(r_h=0.5\), 10\% at \(0.75\) and none at \(1.0\); at \(m=2\), where \(r_h^*=0.42\), they never occur at the sizes studied. Abrupt, avalanche-driven opinion switching is therefore confined to the coupling-dominated side of the field--coupling crossover, and the empirical calibration point (\(m=10\), \(r_h\approx1\)) lies at that crossover. We use this zero-temperature anchor rather than the finite-temperature mean-field boundary, whose location depends on the assumed \(\beta\); the mean-field loops above are kept only as the literature-standard qualitative baseline.

\subsection{A lower-power classical check of the hardware protocol's own axis}\label{results-3-2}

\begin{figure*}[tp]
\includegraphics[width=\linewidth]{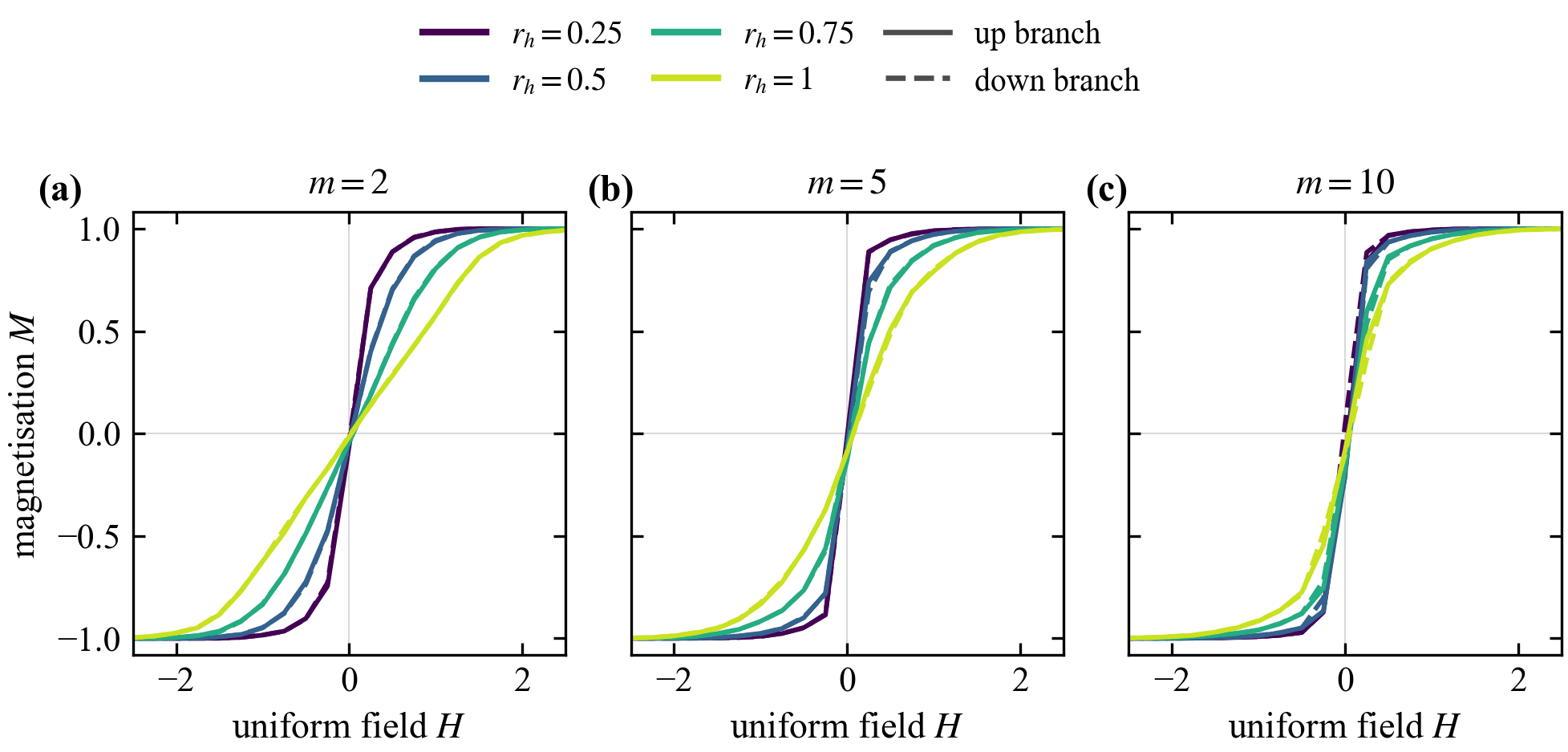}
\caption{SA stepping protocol loops at \(m=2\), 5 and 10, mean of 100 realisations per cell, state carried forward step-to-step; colour gives \(r_h\); solid, up branch; dashed, down branch.}
\label{fig:sastep}
\end{figure*}

The hardware protocol we could actually run (\S\ref{results-3-4}) sweeps conviction strength \(r_h\) itself, not a separate campaign field --- a different axis from \S\ref{results-3-1}'s predictions. As a classical analogue on this axis we ran simulated annealing in steps, carrying the state from one step to the next (\texttt{initial\_states}; 20 sweeps per step, 100 realisations per cell). The loop areas are small and show no consistent density ordering; at \(m=10\) they range from \(0.059\pm0.033\) at \(r_h=0.25\) to \(-0.010\pm0.019\) at \(r_h=1.0\), consistent with zero. A flag for abrupt single-step jumps fires in 99--100\% of the cells, including at \(m=2\), where \S\ref{results-3-1} predicts no lock-in (the exception is \(m=2\), \(r_h=1.0\), at 68\%). The same result was obtained with 10 realisations per cell, so it is not a matter of sample size. The short anneal at each step carries some memory, but the single-step jump size does not discriminate the density ordering of \S\ref{results-3-1}, and we report this check as inconclusive (Fig.~\ref{fig:sastep}).

\subsection{Hardware hysteresis well above the noise floor}\label{results-3-4}

A feasibility pilot (Supplemental Material, Sec.~S1) established the protocol: the anneal is paused at \(s_\text{hold}\) with \texttt{anneal\_schedule} and the gain is ramped during the pause with \texttt{h\_gain\_\allowbreak schedule}. An exploratory Stage 1 (3 realisations per density at each of six settings, \(s_\text{hold}\in\{0.3,0.5,0.7\}\) and pauses of 20 and 100~\(\mu\)s; Sec.~S2 and Table~S1) selected for each density the setting with the largest loop area, subject to chain breaks \(\leq5\%\). \textbf{Stage 2} (30 realisations per density at the chosen setting, 5,400 submissions) is the measurement.

The loop area is \(A=\int|M_\downarrow(r_h)-M_\uparrow(r_h)|\,dr_h\) over \(r_h\in[-R_\text{max},R_\text{max}]\), the axis on which the classical predictions are computed. Because \(A\) integrates an absolute value, it is positive for any noisy pair of branches, so a test of \(A>0\) is not informative. We therefore estimate the noise floor per realisation (Table~\ref{tab:stage2floor}). The per-point scatter \(\sigma\) of \(M\) comes from second differences along each branch (a robust, median-based estimate, which real jumps do not inflate). Two branches that differ only by independent noise of size \(\sigma\) have expected area \((2\sigma/\sqrt\pi)\cdot2R_\text{max}\).

\begin{table}[t]
\tablefit
\caption{Stage 2 loop area against the measured noise floor.}
\begin{adjustbox}{max width=\linewidth}
\begin{tabular}{rrrlrl}
\toprule
\(m\) & \(n\) & loop area \(A\) & 95\% CI & noise floor & excess over floor, 95\% CI \\
\midrule
2 & 30 & 1.08 & [0.80, 1.40] & 0.034 & [0.76, 1.37] \\
5 & 30 & 1.90 & [1.45, 2.36] & 0.038 & [1.42, 2.31] \\
10 & 30 & 3.47 & [2.88, 4.06] & 0.055 & [2.83, 4.05] \\
\bottomrule
\end{tabular}
\end{adjustbox}
\label{tab:stage2floor}
\end{table}

\begin{figure*}[tp]
\includegraphics[width=\linewidth]{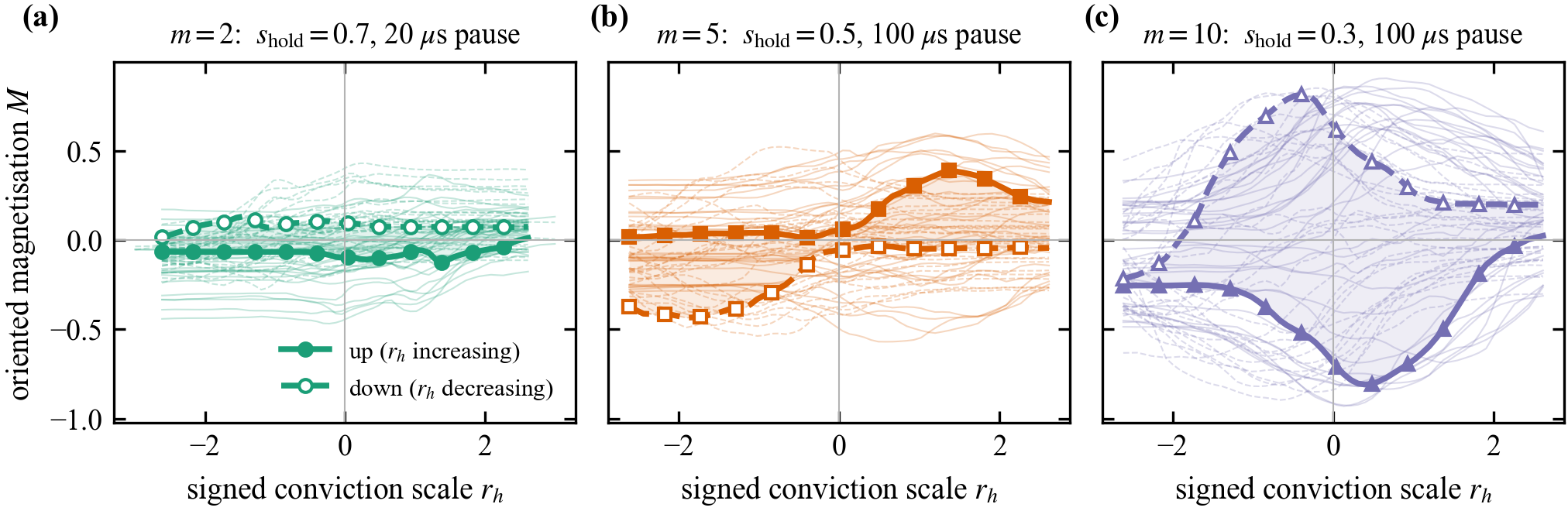}
\caption{Hardware hysteresis loops (Stage 2, \(N=90\)) on the signed conviction axis \(r_h=g\,R_\text{max}\), at the setting chosen per density. Each instance's magnetisation is oriented so that its up branch rises, since the orientation otherwise follows the sign of the instance's net field. Thin lines: all 30 instances (solid, up; dashed, down). Bold: the instance with the median loop area.}
\label{fig:b1loops}
\end{figure*}

The per-point noise is small (\(\sigma=0.006\)--\(0.009\) in \(M\)), and every one of the 90 loops exceeds its floor by more than an order of magnitude. Across Stage 2, the area increases with density (Fig.~\ref{fig:b1loops}; unpaired Mann--Whitney: \(m{=}2<m{=}5\), \(p=3.8\times10^{-3}\); \(m{=}5<m{=}10\), \(p=1.6\times10^{-4}\)).

\textbf{Density ordering at a common setting.} In Stage 2 each density ran at its own pause point: \(s_\text{hold}=0.7\), 0.5 and 0.3 for \(m=2\), 5 and 10. Stage 1 ran all three densities at every setting, with 3 realisations each. At all six common settings the sparsest network has the smallest loop. The two denser networks, however, are ordered \(m{=}5<m{=}10\) at only one of the six; the \(m=5\) loop is the larger at the other five (areas 2.2--3.2 against 2.0--3.0). The loop at \(m=2\) also depends strongly on the pause point: 0.09--0.13 at \(s_\text{hold}=0.3\), 0.46--0.51 at 0.5, and 1.35--1.48 at 0.7. The Stage 2 ordering \(m=5<m=10\) is therefore not separable from the choice of pause point. What is robust across settings is that the sparsest network has the weakest lock-in.

\textbf{Follow-up at a common setting.} To remove the confound between pause point and density, and to measure the noise floor directly, we ran all three densities at one setting (\(s_\text{hold}=0.5\), 20 \(\mu\)s pause), 10 realisations each (the first 10 of Stage 2, same seeds), with three branches per instance on a single embedding: up, down, and a second, independent up branch. The area between the two up branches, \(\int|M_{\uparrow,1}-M_{\uparrow,2}|\,dr_h\), is the noise floor measured the same way as the loop. Every point also stored the mean spin vector, so the overlap with the field pattern, \(q_h=N^{-1}\sum_i s_i\,\mathrm{sign}(h_i)\), is available. The run used 435 s of QPU access time.

\begin{table*}[tp]
\tablefit
\caption{Common-setting follow-up (\(s_\text{hold}=0.5\), 20 \(\mu\)s pause): loop area, measured noise floor, and ratio to the zero-temperature prediction.}
\begin{adjustbox}{max width=\linewidth}
\begin{tabular}{rrrlrrrl}
\toprule
\(m\) & \(n\) & loop area & 95\% CI & measured floor & loops above floor & signed \(q_h\) area \(>0\) & hw / zero-\(T\) (95\% CI) \\
\midrule
2 & 10 & 0.58 & [0.40, 0.78] & 0.015 & 10/10 & 10/10 & 0.75 [0.52, 1.02] \\
5 & 10 & 2.20 & [1.45, 3.00] & 0.014 & 10/10 & 10/10 & 0.98 [0.65, 1.34] \\
10 & 10 & 2.49 & [1.72, 3.36] & 0.019 & 10/10 & 10/10 & 0.66 [0.45, 0.89] \\
\bottomrule
\end{tabular}
\end{adjustbox}
\label{tab:followup}
\end{table*}

\begin{figure*}[tp]
\includegraphics[width=\linewidth]{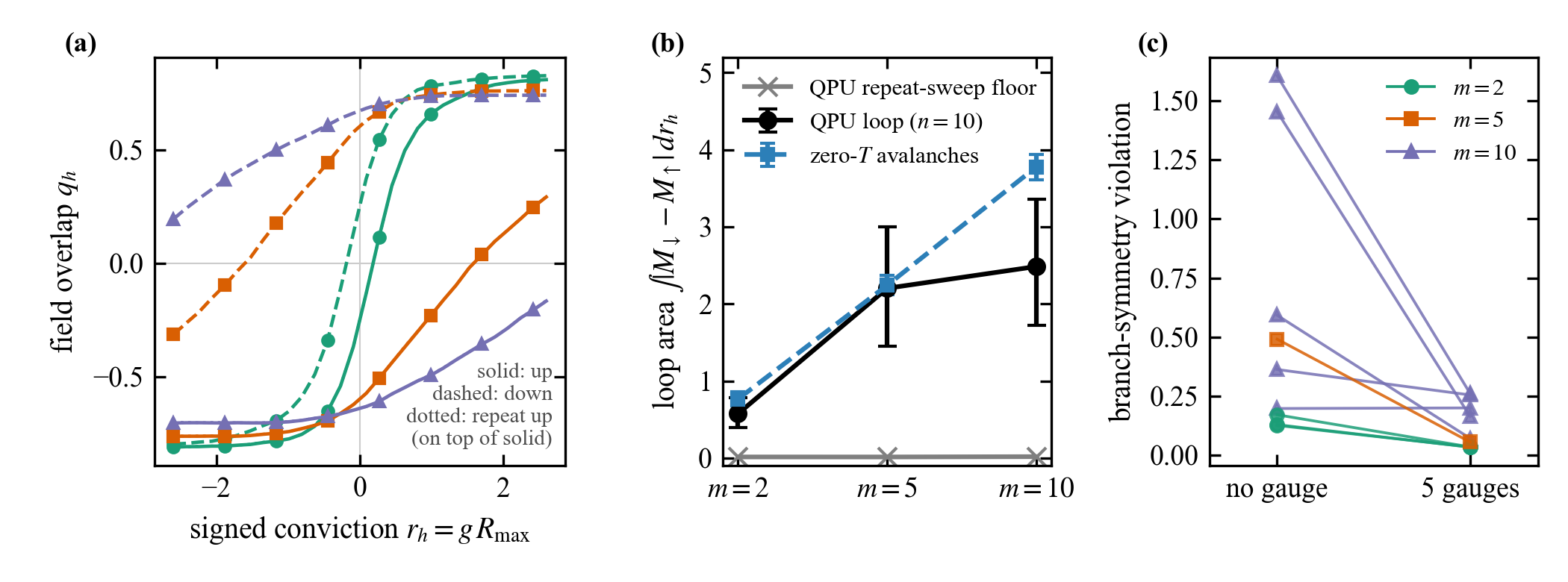}
\caption{QPU follow-up at a common setting (\(s_\text{hold}=0.5\), 20 \(\mu\)s pause, \(N=90\)). (a) Field-overlap loops \(q_h(r_h)\), mean of 10 realisations per density: up (solid), down (dashed) and the repeated up sweep (dotted, lying on the solid line). (b) Loop area on the matched \(r_h\) axis (\(n=10\), bootstrap 95\% CI) with the measured repeat-sweep noise floor and the zero-temperature avalanche prediction (\(n=30\), \(\pm\)s.e.m.). (c) Branch-symmetry violation per instance without and with 5 spin-reversal gauges, same instances and embeddings; colours as in (a).}
\label{fig:followup}
\end{figure*}

The measured floor is at most 8\% of any loop (3\% at \(m=5\) and 10) and lower than the within-branch estimate used above (0.03--0.06), which was therefore conservative. In \(q_h\) every loop has the same orientation (signed area positive in 30 of 30; one-sided Wilcoxon \(p=10^{-3}\) per density): coming from reversed convictions, opinions stay anti-aligned with own leans, and coming from aligned convictions they stay aligned. The sign variation of the signed \(M\) area noted in \S\ref{limitations} is thus a property of \(M\), not of the loops. The \(q_h\) loops also show the density dependence directly (Fig.~\ref{fig:followup}a). At \(m=2\) the up branch spans most of the range (\(q_h\) from \(-0.80\) to \(+0.81\)) with a narrow loop. At \(m=10\) it rises only from \(-0.71\) to \(-0.17\): within the accessible field range most opinions never follow the reversal of their own convictions, and the loop does not close. At this common setting the sparsest network again has the smallest loop (\(m{=}2<m{=}5\), Mann--Whitney \(p=5\times10^{-4}\); \(m{=}2<m{=}10\), \(p=3\times10^{-4}\)), while \(m=5\) and \(m=10\) are not separable (\(p=0.31\)), as in Stage 1.

\subsection{Comparison with matched-axis classical predictions}\label{results-3-5}

Both classical predictions were computed on the hardware's own axis: \(r_h\) swept directly over the hardware's range (\(R_\text{max}\approx2.6\)), with no separate campaign field. The zero-temperature prediction uses exact single-spin-flip avalanche dynamics \cite{ref1} on the same networks.

\begin{table*}[tp]
\tablefit
\caption{Hardware Stage 2 loop area against matched-axis classical predictions.}
\begin{adjustbox}{max width=\linewidth}
\begin{tabular}{rrrlrrr}
\toprule
\(m\) & hardware \(A\) & zero-\(T\) avalanches & hw / zero-\(T\) (95\% CI) & mean field, \(\beta=2\) & hw / MF(\(\beta=2\)) & mean field, \(\beta=1\) \\
\midrule
2 & 1.08 & 0.77 \(\pm\) 0.09 & 1.41 [1.05, 1.83] & 0.69 & 1.56 & 0.00 \\
5 & 1.90 & 2.24 \(\pm\) 0.12 & 0.85 [0.65, 1.05] & 2.60 & 0.73 & 1.74 \\
10 & 3.47 & 3.78 \(\pm\) 0.17 & 0.92 [0.76, 1.07] & 4.04 & 0.86 & 3.47 \\
\bottomrule
\end{tabular}
\end{adjustbox}
\label{tab:matchedaxis}
\end{table*}

At \(m=5\) and \(m=10\) the Stage 2 loop area agrees with the zero-temperature avalanche prediction to within its confidence interval (Fig.~\ref{fig:matchedaxis}a). At the common setting of the follow-up the ratios are 0.75, 0.98 and 0.66 at \(m=2\), 5 and 10 (Table~\ref{tab:followup}). Across all pause points tested the ratio stays within 0.54--1.41 at \(m=5\) and 10, but spans 0.12--1.93 at \(m=2\), so the magnitude agreement holds for the denser networks and the sparsest network's loop is set mainly by the pause point. At \(m=10\) the hardware loop is truncated by the field range (it does not close), which lowers its area relative to the zero-temperature loop. The mean-field values depend on the assumed \(\beta\) and bracket the data, so mean field serves only as a qualitative baseline here. The agreement at the two denser densities is for the Stage 2 setting, which was chosen to maximise the loop. Across the other Stage 1 settings, the hardware/zero-\(T\) ratio ranges over 0.98--1.41 at \(m=5\) and 0.54--0.79 at \(m=10\) (3 realisations each; Supplemental Table~S1).

\begin{figure*}[tp]
\includegraphics[width=\linewidth]{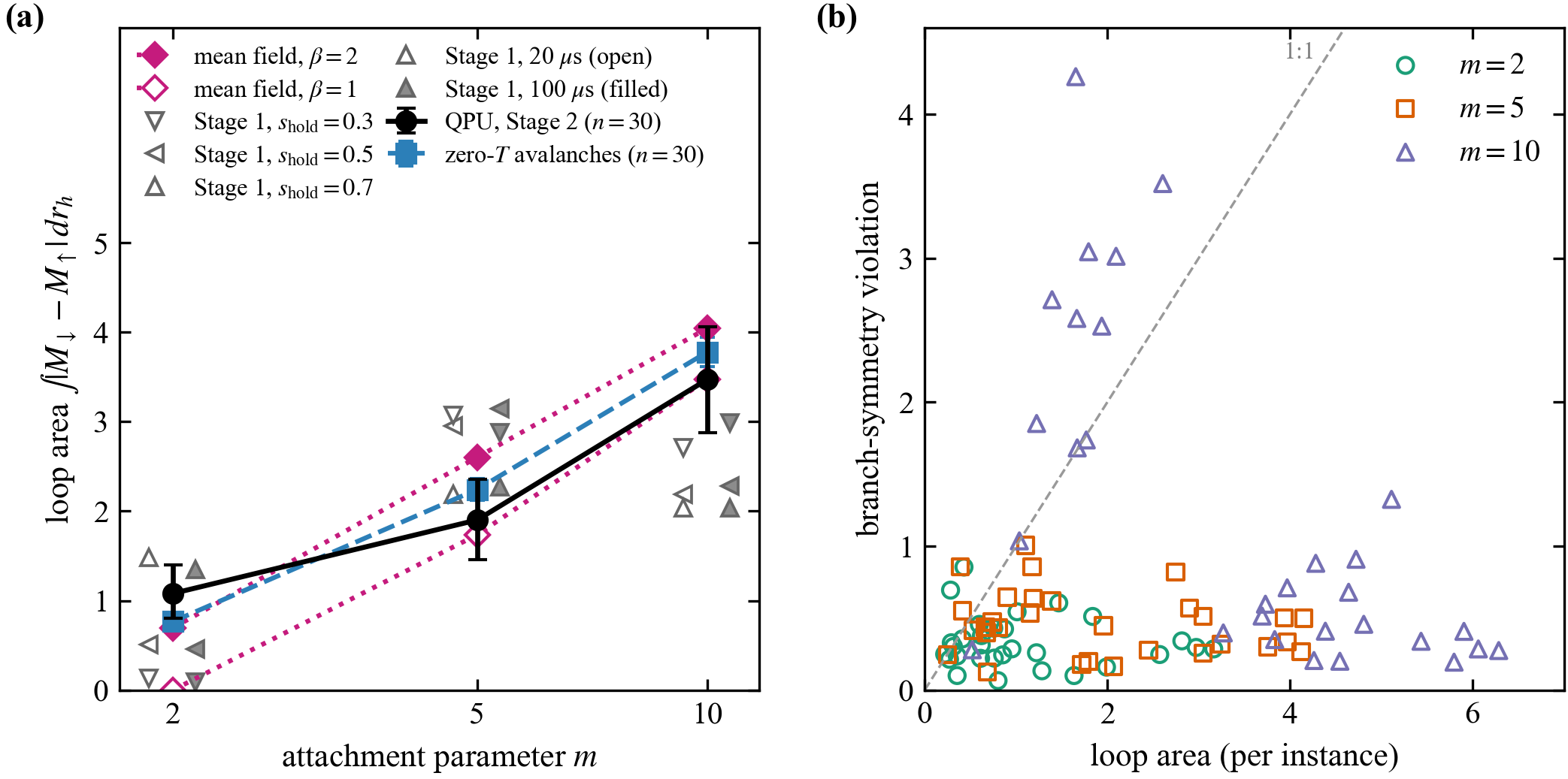}
\caption{(a) Loop area versus density on the matched \(r_h\) axis: hardware Stage 2 (black, \(n=30\), bootstrap 95\% CI), hardware Stage 1 at each common setting (grey; Supplemental Table~S1; open, 20 \(\mu\)s pause; filled, 100 \(\mu\)s pause; \(n=3\)), zero-temperature avalanche dynamics (blue, \(n=30\), \(\pm\)s.e.m.) and mean field at \(\beta=1,2\). (b) Per-instance branch-symmetry violation against loop area; dashed line, 1:1.}
\label{fig:matchedaxis}
\end{figure*}

At \(m=2\) the hardware loop is larger than the zero-temperature prediction. On a Bethe lattice with coordination 3, zero-temperature RFIM hysteresis has no macroscopic jump, whereas coordination \(\geq4\) does \cite{ref16}. The realised mean degree at \(m=2\) is 3.8, and the zero-\(T\) dynamics indeed show no system-spanning avalanches there (\S\ref{results-3-1}). The excess at \(m=2\) is largest at the latest pause point (\(s_\text{hold}=0.7\), where the transverse field is weakest) and almost vanishes at \(s_\text{hold}=0.3\); at the common setting \(s_\text{hold}=0.5\) the ratio is 0.75. Its shape also differs from the denser loops (Fig.~\ref{fig:b1loops}). The two branches are offset by a nearly constant amount over the whole sweep and do not close at the ends, as expected if the state set at the start of each branch never relaxes during the pause. That pattern is what rate-dependent (dynamical) hysteresis would produce. In a finite-time sweep, a system whose dynamics freeze out before the sweep ends \cite{ref19} retains memory even without an avalanche transition. Sweep-rate dependence of hysteresis loops in uniform-field models has been measured on D-Wave processors and explained by Landau--Zener transitions combined with domain-wall kinetics \cite{ref27}.

\textbf{Branch symmetry.} Because \(H(-\mathbf{s};g)=H(\mathbf{s};-g)\), an ideal device satisfies \(M_\uparrow(g)=-M_\downarrow(-g)\). The integrated violation \(\int|M_\uparrow(r_h)+M_\downarrow(-r_h)|\,dr_h\) is 0.33 [0.27, 0.40], 0.46 [0.39, 0.54] and 1.25 [0.85, 1.66] at \(m=2\), 5 and 10. That is 31\%, 24\% and 36\% of the loop area, and it exceeds the loop area in 4, 2 and 9 of 30 instances respectively (Fig.~\ref{fig:matchedaxis}b). This is a direct, model-free measurement of a static bias of the kind documented as integrated control error \cite{ref12}. Spin-reversal gauges are the standard way to average such a bias out \cite{ref20}. In the follow-up we re-ran 9 of the common-setting instances (5 at \(m=10\), 3 at \(m=2\), 1 at \(m=5\); the run reached its QPU budget before the other two at \(m=5\)) on the same embeddings with each point split over 5 random gauges of 100 reads. The violation fell from 0.57 to 0.12 on average, in 8 of 9 instances (paired one-sided Wilcoxon \(p=0.004\); Fig.~\ref{fig:followup}c), so most of it is a static bias. The loop area changed from 1.63 to 1.32 (\(p=0.16\), not significant): the hysteresis is not an artefact of the bias.

\textbf{Bias and loop size at the highest density.} At \(m=10\) the instances with the largest violation have the smallest loops (Fig.~\ref{fig:matchedaxis}b): per-instance loop area and violation are anticorrelated (Spearman \(\rho=-0.61\), bootstrap 95\% CI \([-0.81,-0.27]\), \(p=4\times10^{-4}\)), and the 9 instances whose violation exceeds their loop area have a mean area of 1.78, against 4.19 for the other 21. There is no such relation at \(m=2\) (\(\rho=-0.06\), \([-0.40,0.28]\)) or \(m=5\) (\(\rho=-0.15\), \([-0.46,0.21]\)). The instance's normalised net field \(|\sum_ih_i|/\sum_i|h_i|\), which drives the signed \(M\) response, does not explain it: at \(m=10\) it is uncorrelated with both the area (\(\rho=0.06\)) and the violation (\(\rho=-0.03\)). If the static bias suppressed the loop, the Stage 2 mean at \(m=10\) would underestimate the bias-free loop, and its agreement with the zero-temperature prediction (Table~\ref{tab:matchedaxis}) would be partly coincidental. The gauge test argues against that reading, since removing most of the violation did not enlarge the loops (\(m=10\): 1.89 ungauged, 1.41 gauged, \(n=5\)). That test was run at a different setting (\(s_\text{hold}=0.5\), 20~\(\mu\)s pause, against \(s_\text{hold}=0.3\), 100~\(\mu\)s in Stage 2), so the anticorrelation is reported as observed and unexplained. This analysis was made after the data had been examined and was not pre-registered.

\subsection{Continued influence: retraction and correction}\label{results-cie}

\textbf{Protocol.} The loops above start from saturated states (every opinion aligned with the field). A misinformation episode (protocol U) starts instead from an ordinary population. We start from each voter's own lean, \(s_i=\mathrm{sign}(h_i)\) (independents, \(h_i=0\), drawn at random), relaxed by zero-temperature single-spin-flip dynamics \cite{ref1} at zero campaign field. Its mean opinion is \(M_0\). A uniform misinformation field is then raised from 0 to \(H_\text{mis}>0\) and lowered back to 0 (retraction), all with event-driven dynamics that is exact for the update rule used (most unstable spin first; \S\ref{methods}). With antagonistic ties the zero-temperature dynamics is not Abelian, so the final state can depend on the order of flips. Replacing the rule by random sequential updates of unstable spins changes \(P\) in single realisations (mean absolute change 0.02--0.08), but not the cell means, which agree within 0.02 at all 18 cells tested; random tie-breaking changes nothing measurable (post hoc control; \S\ref{methods}). The shift that remains, \(\Delta M_\text{ret}=M-M_0\), is the continued influence, and its share of the peak shift, \(P=\Delta M_\text{ret}/\Delta M_\text{peak}\), is the persistence. For any single-valued response, one fixed by the present field and not by its history, \(P=0\) by construction. The microscopic dynamics is itself Markovian; the memory is carried by the current state and appears as history dependence of the coarse-grained \(M\). After retraction a counter-field (correction) is lowered until \(M\le M_0\), at \(-H_c\), and then released back to zero, after which the fraction of voters not in their original state is \(d_\text{fin}\). The grid is \(m\in\{2,5,10\}\), \(\alpha\in\{0.05,0.1,0.2,0.35,0.5\}\), \(r_h\in\{0.25,0.5,1,1.5\}\) and \(H_\text{mis}\in\{0.25,\dots,4\}\), with 30 realisations per cell. Six hypotheses (C1--C6) and their decision rules were recorded and committed before any data were generated (\S\ref{methods}). The event-driven dynamics agree spin for spin with brute-force fine stepping (45 test instances), and they reproduce the zero-temperature loop areas of \S\ref{results-3-5} on the follow-up instances (0.73, 2.22 and 3.91 against 0.77, 2.24 and 3.78).

\textbf{Misinformation persists after retraction (C1, supported).} The remaining shift has a 95\% CI above zero in 89 of the 90 cells at \(m\ge5\), \(\alpha\le0.2\), \(r_h\le1\) and \(H_\text{mis}\ge1\). How much persists depends on the strength of the misinformation (\(\alpha=0.2\), \(r_h=1\)). At \(m=2\) and 5, \(P\) is largest for moderate misinformation (0.21 and 0.51 at \(H_\text{mis}=0.5\)). It then falls to a plateau (0.09 and 0.37) once the misinformation converts almost everyone it can (\(\Delta M_\text{peak}\approx1\) for \(H_\text{mis}\ge2\)). At \(m=10\) it rises to a plateau of about 0.6. In absolute terms weak misinformation leaves little: at \(H_\text{mis}=0.25\) the peak shift is only 0.07--0.09.

\textbf{Density and conviction (C2, supported).} At \(\alpha=0.2\), \(H_\text{mis}=2\) and raw conviction strength (\(r_h=1\)), \(P=0.10\) [0.07, 0.12], 0.37 [0.32, 0.42] and 0.60 [0.53, 0.66] at \(m=2\), 5 and 10 (Fig.~\ref{fig:cie}c). At every \(r_h\le1\), \(P\) at \(m=2\) lies below \(m=5\) and 10 with non-overlapping CIs; \(m=5\) and 10 are separated only at \(r_h=1\) (at \(r_h=0.25\) and 0.5 their CIs overlap: 0.85 [0.80, 0.89] against 0.84 [0.78, 0.90], and 0.73 [0.68, 0.78] against 0.78 [0.69, 0.85]). Stronger convictions make the population more reversible: at \(m=10\), \(P\) falls from 0.84 [0.78, 0.90] at \(r_h=0.25\) to 0.38 [0.31, 0.46] at \(r_h=1.5\). This is the coupling-dominated side of the field--coupling crossover of the companion paper \cite{ref9}, where avalanche-driven lock-in sets in (\S\ref{results-3-1}).

\begin{figure*}[tp]
\includegraphics[width=\linewidth]{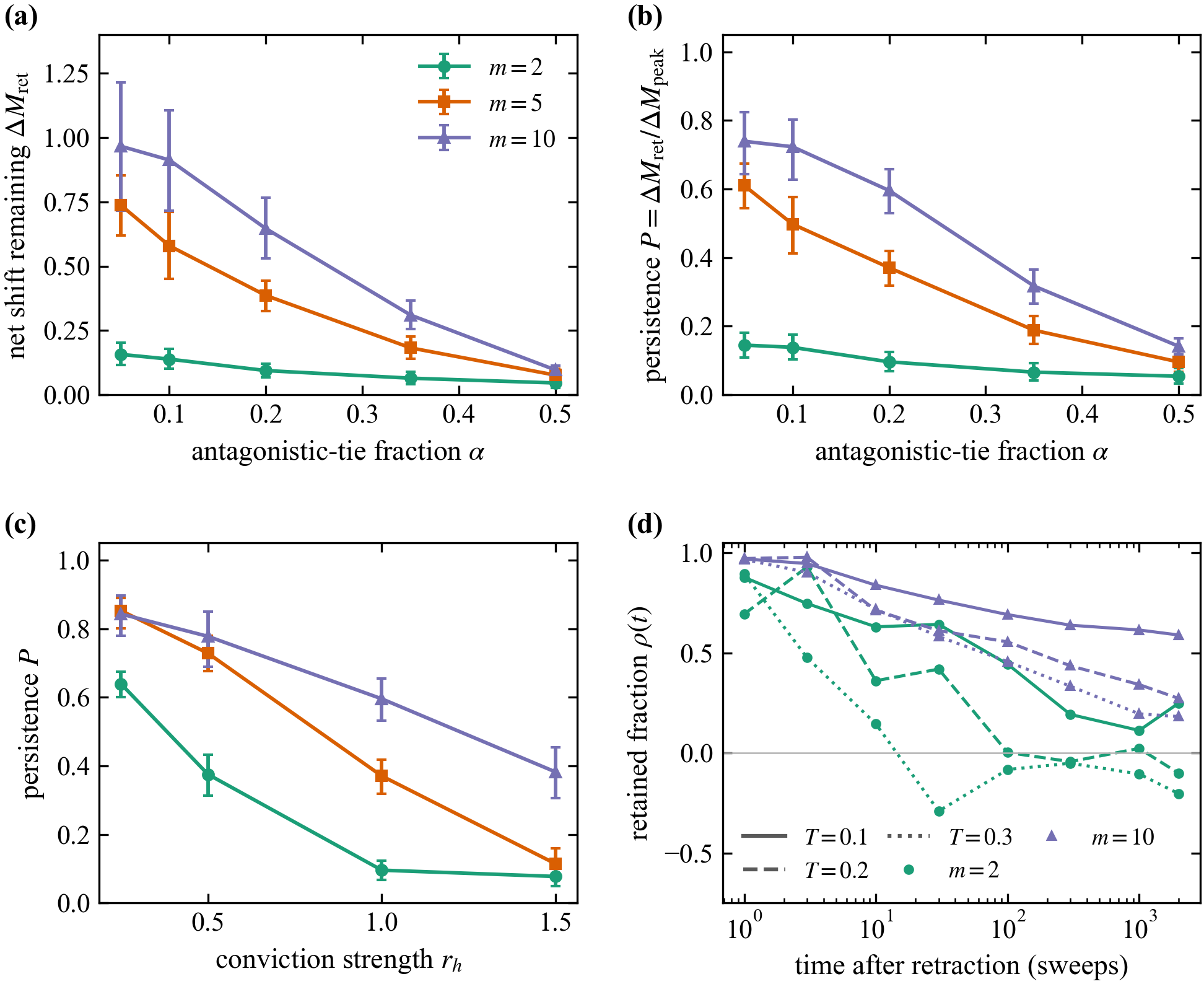}
\caption{Continued influence in the zero-temperature RFIM (protocol U, \(N=90\), 30 realisations per point, bootstrap 95\% CIs). (a) Net shift remaining after the misinformation field (\(H_\text{mis}=2\)) is retracted, against the fraction of antagonistic ties \(\alpha\), at \(r_h=1\). (b) The same as a fraction of the peak shift, \(P\). (c) \(P\) against conviction strength at \(\alpha=0.2\). (d) Retained fraction \(\rho(t)\) after retraction under Metropolis dynamics at \(T=0.1\), 0.2, 0.3 (\(\alpha=0.2\), \(r_h=1\); mean of 20 realisations \(\times\) 2 runs, only realisations with a shift of at least two voters).}
\label{fig:cie}
\end{figure*}

\textbf{Antagonistic ties (C3, supported).} Antagonistic ties make misinformation less persistent (Fig.~\ref{fig:cie}a,b). At \(r_h=1\), \(H_\text{mis}=2\), \(P\) falls from 0.74 [0.64, 0.83] at \(\alpha=0.05\) to 0.14 [0.12, 0.17] at \(\alpha=0.5\) at \(m=10\), and from 0.61 to 0.10 at \(m=5\). The steepest drop at \(m=10\) is between \(\alpha=0.2\) and 0.35 (0.60 to 0.32), where system-spanning avalanches disappear in the same model's zero-temperature dynamics (our analysis of the zero-temperature avalanche statistics; not shown). This part was recorded as exploratory.

\begin{figure*}[tp]
\includegraphics[width=\linewidth]{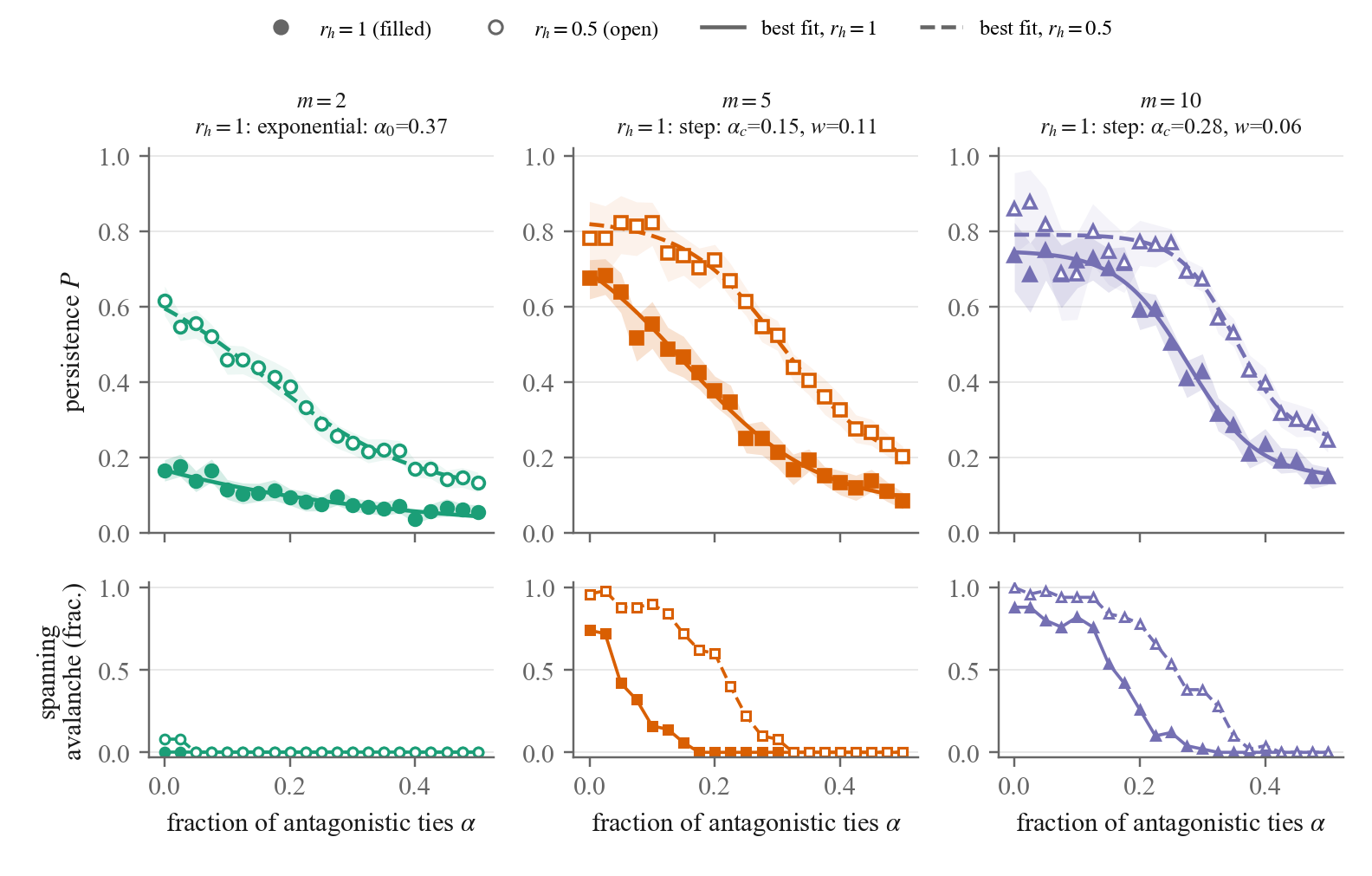}
\caption{Persistence against the fraction of antagonistic ties on a fine grid (protocol U, \(N=90\), \(H_\text{mis}=2\), 50 realisations per point; exploratory). Top: \(P(\alpha)\) at \(r_h=1\) (filled) and 0.5 (open) with bootstrap 95\% CIs and the form with the smallest leave-one-out error (parameters for \(r_h=1\) above each panel). Bottom: fraction of realisations whose largest avalanche on the up sweep flips more than half of the voters, on the same instances.}
\label{fig:alphafine}
\end{figure*}

\textbf{Frustration or weaker reinforcement? (post hoc control).} Raising \(\alpha\) adds competing interactions and also lowers the mean coupling, \(\langle J\rangle=\langle|J|\rangle(1-2\alpha)\). We separated the two at \(m=2\), 5 and 10, \(r_h=1\), \(H_\text{mis}=2\) and \(\alpha=0\)--0.5 (50 realisations per point, the instances of Fig.~\ref{fig:alphafine}; \S\ref{methods}). With every tie made friendly and weakened to the same mean coupling, \(|J_{ij}|(1-2\alpha)\), there is no frustration, yet \(P\) falls at least as fast as in the full model at every density, and faster beyond \(\alpha=0.2\) (at \(m=10\): 0.58 against 0.59 at \(\alpha=0.2\), 0.04 against 0.23 at \(\alpha=0.4\); at \(m=5\): 0.26 against 0.38 and 0.04 against 0.13). With the signed ties rescaled so that the mean coupling stays at its \(\alpha=0.2\) value, persistence no longer shows the decline of the full model: it rises with \(\alpha\) at \(m=2\) and 5 (\(m=5\): 0.20 at \(\alpha=0\), 0.43 at \(\alpha=0.4\)) and is non-monotonic at \(m=10\), rising from 0.60 at \(\alpha=0\) to 0.64 at \(\alpha=0.3\) and then falling to 0.47 at \(\alpha=0.4\) (Supplemental Fig.~S1). Weakening the net reinforcement is therefore sufficient to explain the decrease of persistence with \(\alpha\); frustration itself is not required. The rescaling also changes the magnitudes and variance of the couplings, so these controls do not isolate every contribution of frustration. The fraction \(\alpha\) is not itself a measure of frustration, and C3 should be read as a statement about antagonistic ties, not about frustration. Without any ties, \(P=0.07\)--0.09 at every \(\alpha\) and density. This floor comes from the independents (\(h_i=0\), 7--8\% of voters): a field sets their opinion, and nothing restores it when the field is removed. The persistence that social coupling adds is \(P\) minus this floor, 0.01, 0.30 and 0.52 at \(m=2\), 5 and 10 (\(\alpha=0.2\)), so at \(m=2\) almost all of the persistence is the independents'.

\textbf{A local-stability predictor (post hoc).} A converted voter, one whose opinion opposes its own conviction (\(s_ih_i<0\)), keeps the misinformation after retraction only if its neighbours hold it there, \(s_i\sum_jJ_{ij}s_j\ge r_h|h_i|\). This form of the inequality applies to converted voters only; for the general condition used in \(P_1\), \(s_i(r_hh_i+\sum_jJ_{ij}s_j)\ge0\), see \S\ref{methods}. Evaluating this margin in the peak state, as if the field were removed while nobody else moved, gives a parameter-free estimate \(P_1\): the share of the peak shift carried by voters that would be stable at zero field. \(P_1\) tracks \(P\) across realisations (correlation 0.91 over the 900 realisations above) and across cells (0.97). It exceeds \(P\) in every cell (root-mean-square difference 0.19), least at \(m=10\) (0.72 against 0.59 at \(\alpha=0.2\)) and most at \(m=2\) (0.33 against 0.09), because retraction unravels part of the retained state through avalanches of back-flips that a one-step margin ignores. It is a parameter-free first-order estimate (Supplemental Fig.~S2), not a theory of \(P\). It overestimated \(P\) in every cell here, but it is not a guaranteed bound: in a frustrated system a later rearrangement can also stabilise a voter that was unstable in the peak state. It identifies the zero-field stability margin of weakly convinced, well-connected voters as the quantity that sets persistence (C5).

\textbf{Shape of \(P(\alpha)\) (exploratory).} To describe the dependence in detail we repeated protocol U on a grid of 21 values of \(\alpha\) from 0 to 0.5, at \(r_h=1\) and 0.5, with 50 realisations per point (Fig.~\ref{fig:alphafine}; realisations at the original grid points reproduce the original data exactly). Three forms were fitted to each curve and compared by leave-one-out prediction error. At \(m=2\) and \(r_h=1\), \(P\) is small and falls roughly exponentially, \(P\approx0.17\,e^{-\alpha/0.37}\). At \(m=5\) and 10 a logistic step fits best, \(P=b+(P_\text{max}-b)/[1+e^{(\alpha-\alpha_c)/w}]\). The step centre moves to larger \(\alpha\) and the step sharpens as density increases: \(\alpha_c=0.15\), \(w=0.11\) at \(m=5\) and \(\alpha_c=0.28\), \(w=0.06\) at \(m=10\) (\(r_h=1\)). Weaker convictions shift it further (\(\alpha_c=0.31\) and 0.36 at \(r_h=0.5\)). In each of these four cases the steepest drop lies just below the \(\alpha\) beyond which no realisation has an avalanche flipping more than half of the voters (0.175, 0.325, 0.325 and 0.425). The leave-one-out error of the logistic fits is 1.1--2.3 times the standard error of a point. The step is a crossover in a finite system: \(P\) at the crossover is stable from \(N=60\) to 300 (below), but we did not perform finite-size scaling, and no phase transition is claimed. Persistence does not require such avalanches, however: at \(m=2\) and \(r_h=0.5\) it is 0.62 at \(\alpha=0\) although they occur in only 8\% of realisations there. We also tested whether \(P\) from all densities, conviction strengths and the four network families falls on one curve of the mean-field coupling-to-disorder ratio \(k\langle J\rangle/\sigma_h\), or on one surface of that ratio and the random-bond ratio \(\sqrt{k\,\mathrm{Var}\,J}/\sigma_h\). It does not: the cross-validated error is 0.08--0.20, against 0.02 for the noise. Because the zero-temperature hysteresis of the RFIM on random graphs depends explicitly on the coordination number \cite{ref16}, a closed form for \(P(\alpha)\) would need a cavity treatment that includes antagonistic bonds and heterogeneous degrees, which we leave open.

\textbf{Correction brings back the average while applied, not the population (C4, supported).} The counter-field needed to bring \(M\) back to \(M_0\) is \(H_c/H_\text{mis}=0.16\) [0.13, 0.19] at \(m=5\) and 0.27 [0.23, 0.31] at \(m=10\). After the correction is released, voters are not back where they started in 83\% (\(m=5\)) and 90\% (\(m=10\)) of realisations, with \(d_\text{fin}=0.07\) and 0.12 of the population. At \(m=10\) the correction also over-shoots: the mean opinion ends at \(-0.14\) [\(-0.23\), \(-0.06\)] relative to \(M_0\), i.e.\ beyond the starting point in the direction of the correction. At \(m=5\) it ends at \(-0.02\) [\(-0.06\), 0.02]. Not every changed voter is hidden from \(M\): a net change \(|M_f-M_0|\) requires at least \(|M_f-M_0|/2\) changed voters, so the rearrangement invisible in \(M\) is \(d_\text{hidden}=d_\text{fin}-|M_f-M_0|/2\) (per realisation; post hoc). Equivalently, \(d_\text{hidden}=2\min(f_{+-},f_{-+})\), where \(f_{+-}\) and \(f_{-+}\) are the fractions of voters that switched from \(+1\) to \(-1\) and from \(-1\) to \(+1\) between the initial and final states: it counts the switches in one direction that are cancelled in \(M\) by switches in the other. It is 0.025 [0.016, 0.036] at \(m=5\) and 0.030 [0.018, 0.043] at \(m=10\), 38\% and 25\% of the changed voters. At \(m=10\) most of the population's difference is therefore the overshoot, and about 3\% of voters are rearranged without any trace in the average. The hidden part grows with the fraction of antagonistic ties, from 0.00 at \(\alpha=0.05\) to 0.08 [0.05, 0.10] at \(\alpha=0.5\) (\(m=10\)). Experiments on individuals show a related split: a correction can remove the false belief while leaving about half of its effect on attitudes \cite{ref34}, and fact-checks correct factual beliefs while barely changing candidate evaluations \cite{ref38}.

\textbf{Who keeps the misinformation (C5, supported).} Among voters whose own lean opposes the misinformation and who adopted it at the peak, those still holding it after retraction have higher degree and weaker convictions than those who reverted. At \(m=10\) (584 retained, 444 reverted, pooled over realisations): mean degree 14.8 against 9.0, \(|h_i|\) 1.16 against 1.47. At \(m=5\): 11.2 against 7.0, and 0.99 against 1.45 (one-sided Mann--Whitney \(p<10^{-16}\) in each case, the pre-registered test, which pools voters across networks). Because voters of one network are not independent, we repeated the comparison with one value per network (the difference between the means of its retained and reverted voters). Retained voters have the higher mean degree in 29 of 30 networks at both \(m=5\) and \(m=10\) (by 4.3 [3.5, 5.2] and 5.4 [4.6, 6.3]) and the weaker mean conviction in 28 and 27 of 30 (by 0.53 [0.43, 0.62] and 0.30 [0.23, 0.35]; one-sided Wilcoxon signed-rank \(p<10^{-7}\) in each case). This network-level check was added after the data were analysed. On these networks, retention is a property of well-connected voters held by their neighbours against their own lean, the same voters that switch last in the companion paper's exact ground states \cite{ref9}.

\textbf{Finite temperature (C6, partly supported).} The memory is not permanent. After retraction we run Metropolis dynamics at temperature \(T\) and compare with a control copy started from the original population; the retained fraction \(\rho(t)\) is the difference in \(M\) between the two, relative to \(\Delta M_\text{ret}\). It decays at every \(T\) tested (Fig.~\ref{fig:cie}d), more slowly on denser networks. After 1000 sweeps at \(T=0.1\), \(\rho=0.62\) [0.44, 0.77] at \(m=10\) against 0.11 [\(-0.07\), 0.34] at \(m=2\). At \(T=0.2\) and 0.3 the means keep that order (0.34 against 0.02; 0.20 against \(-0.10\)) but the CIs overlap, so the pre-registered rule holds at \(T=0.1\) only. Only 12 of 20 realisations at \(m=2\) had a measurable shift to follow. The decay of \(\rho(t)\) plays the role of a memory kernel: it is an output of the model, not an assumption, and its time scale depends on the density of the network and on the temperature.

\textbf{Network size.} All results above use \(N=90\). We repeated protocol U at \(N=60\), 150 and 300 (\(m\in\{2,5,10\}\), \(\alpha\in\{0.05,0.2,0.5\}\), \(r_h\in\{0.25,1,1.5\}\), 30 realisations per cell; three hypotheses recorded before the run, \S\ref{methods}). The orderings of C2 and C3 hold with non-overlapping CIs at every \(N\): at \(r_h=1\), \(H_\text{mis}=2\) and \(\alpha=0.2\), \(P=0.09\)--0.10 at \(m=2\), 0.33--0.37 at \(m=5\) and 0.56--0.61 at \(m=10\) across \(N=60\)--300; at \(m=10\), \(P\) falls from 0.64--0.83 at \(\alpha=0.05\) to 0.11--0.15 at \(\alpha=0.5\), and from 0.76--0.86 at \(r_h=0.25\) to 0.28--0.38 at \(r_h=1.5\). The correction field is also stable, \(H_c/H_\text{mis}=0.16\)--0.17 at \(m=5\) and 0.26--0.30 at \(m=10\), as is \(d_\text{fin}=0.07\) at \(m=5\). At \(m=10\), \(d_\text{fin}\) is 0.15, 0.12, 0.15 and 0.17 at \(N=60\), 90, 150 and 300, so the value at \(N=90\) is the lowest of the four. The generator caps the degree at 20 for every \(N\), so the mean degree at \(m=10\) falls slightly with \(N\) (13.0 at \(N=60\), 11.0 at \(N=300\)). This check was added after the \(N=90\) results had been analysed.

\textbf{Network family.} The networks above are degree-capped Barab\'asi--Albert graphs, whose hubs carry the retention (C5). We repeated protocol U at \(N=90\) on three families matched to each of these instances, with the same convictions \(h_i\) and the same number of ties: random-regular graphs (every voter has the same degree), Erd\H{o}s--R\'enyi graphs, and configuration-model graphs with the same degree sequence (\(m\), \(\alpha\) and \(r_h\) as in the network-size check; four hypotheses recorded before the run, \S\ref{methods}). Persistence, the density ordering, the ordering in \(\alpha\) and the conviction ordering hold in every family with non-overlapping CIs. Its size depends on the family: at \(\alpha=0.2\), \(r_h=1\), \(H_\text{mis}=2\), \(P=0.24\), 0.31 and 0.29 at \(m=5\) (random-regular, Erd\H{o}s--R\'enyi, configuration model) against 0.37 on the original networks, and 0.76, 0.68 and 0.61 at \(m=10\) against 0.60. Hubs are therefore not needed for persistence: on random-regular graphs, which have none, it is the largest at \(m=10\). Who retains depends on the family in the expected way. Retained voters have weaker convictions than reverted ones in every family (by 0.27--0.50 in \(|h_i|\), in 25--29 of 28--30 networks per family and density). Their degree advantage is 1.5--1.9 on Erd\H{o}s--R\'enyi graphs, whose degrees vary little, 3.2--5.5 on configuration-model graphs, which keep the hubs, and absent by construction on random-regular graphs.

\subsection{Agreement with own lean on the hardware}\label{results-hwqh}

\begin{figure*}[tp]
\includegraphics[width=\linewidth]{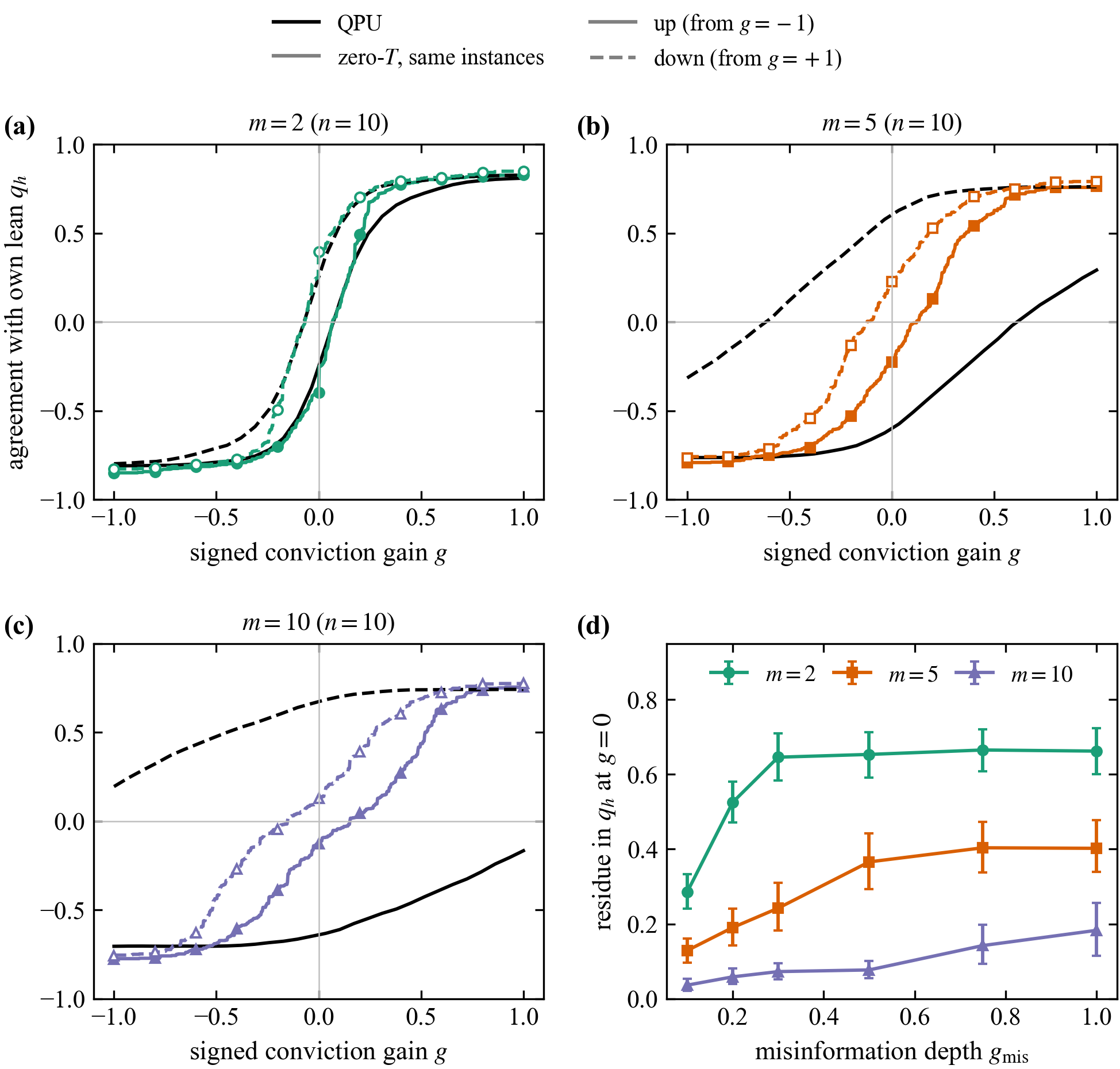}
\caption{(a--c) Agreement with own lean \(q_h\) along the hardware's signed-conviction axis: QPU follow-up (black; \(s_\text{hold}=0.5\), 20~\(\mu\)s pause, ungauged) and zero-temperature dynamics on the same ten instances per density (colour). Solid, up branch from \(g=-1\); dashed, down branch from \(g=+1\); mean of 10 instances. (d) Zero-temperature predictions for a hardware retraction run (protocol S, 30 Stage 2 instances per density, bootstrap 95\% CIs): residue in \(q_h\) at \(g=0\) against the depth of the misinformation reversal \(g_\text{mis}\).}
\label{fig:hwqh}
\end{figure*}

The hardware loops of \S\ref{results-3-4} can be read the same way. On the up branch, convictions start fully reversed (\(g=-1\)), pass through zero and are restored. The agreement with own lean, \(q_h\), at \(g=0\) is what the reversal has left behind, and the gain at which \(q_h\) crosses zero is the correction it takes to undo it. The follow-up stored \(q_h\) at every point, so we compare it with zero-temperature dynamics on the same ten instances per density, on the same axis (Fig.~\ref{fig:hwqh}a--c). This comparison was made after the hardware data had been examined.

At \(m=2\) hardware and theory agree on the correction: \(q_h\) crosses zero at \(g=0.071\) [0.056, 0.086] on the hardware and 0.072 [0.058, 0.089] at zero temperature. The hardware retains less at \(g=0\) (\(q_h=-0.25\) against \(-0.40\)). At \(m=5\) and 10 the hardware retains far more. At \(g=0\), \(q_h=-0.60\) [\(-0.63\), \(-0.57\)] and \(-0.64\) [\(-0.70\), \(-0.59\)] on the hardware, against \(-0.23\) and \(-0.13\) at zero temperature. The crossing is at \(g=0.61\) at \(m=5\) against 0.12, and at \(m=10\) nine of ten hardware instances never cross within the accessible range, against a zero-temperature crossing at 0.17. The gap between branches at \(g=0\) is 1.20 and 1.31 on the hardware against 0.45 and 0.26 (paired Wilcoxon \(p=0.002\) at each density). The magnetisation loop areas on these instances agree within a factor of 0.66--0.98 (Table~\ref{tab:followup}), so the excess is specific to the overlap with own leans.

Zero-temperature dynamics relaxes completely at every step. The hardware, paused at \(s_\text{hold}=0.5\) for 20~\(\mu\)s per point, need not: a state whose dynamics freeze before the sweep ends keeps its memory without any metastable trapping \cite{ref19}. This is the same rate-dependent hysteresis invoked for the sparsest network in \S\ref{results-3-5}, here at the denser networks and in a different order parameter. Section~\ref{results-pause} tests this by lengthening the pause.

\subsection{Pause-duration test}\label{results-pause}

If the excess retention of \S\ref{results-hwqh} is freeze-out, the residue at \(g=0\) should move towards the zero-temperature value as the pause at \(s_\text{hold}\) is lengthened; if it is a metastable state that zero-temperature single-spin dynamics misses, it should not depend on the pause. We ran the follow-up protocol at \(m=5\) and 10 (the same ten instances per density) with pauses of 20, 200 and 1996~\(\mu\)s at \(s_\text{hold}=0.5\), with 5 spin-reversal gauges per point, on \texttt{Advantage2\_system1} on 2026-12-25 (\S\ref{methods}). The design, the primary statistic and a decision rule were committed before any data were taken.

\begin{figure*}[tp]
\includegraphics[width=\linewidth]{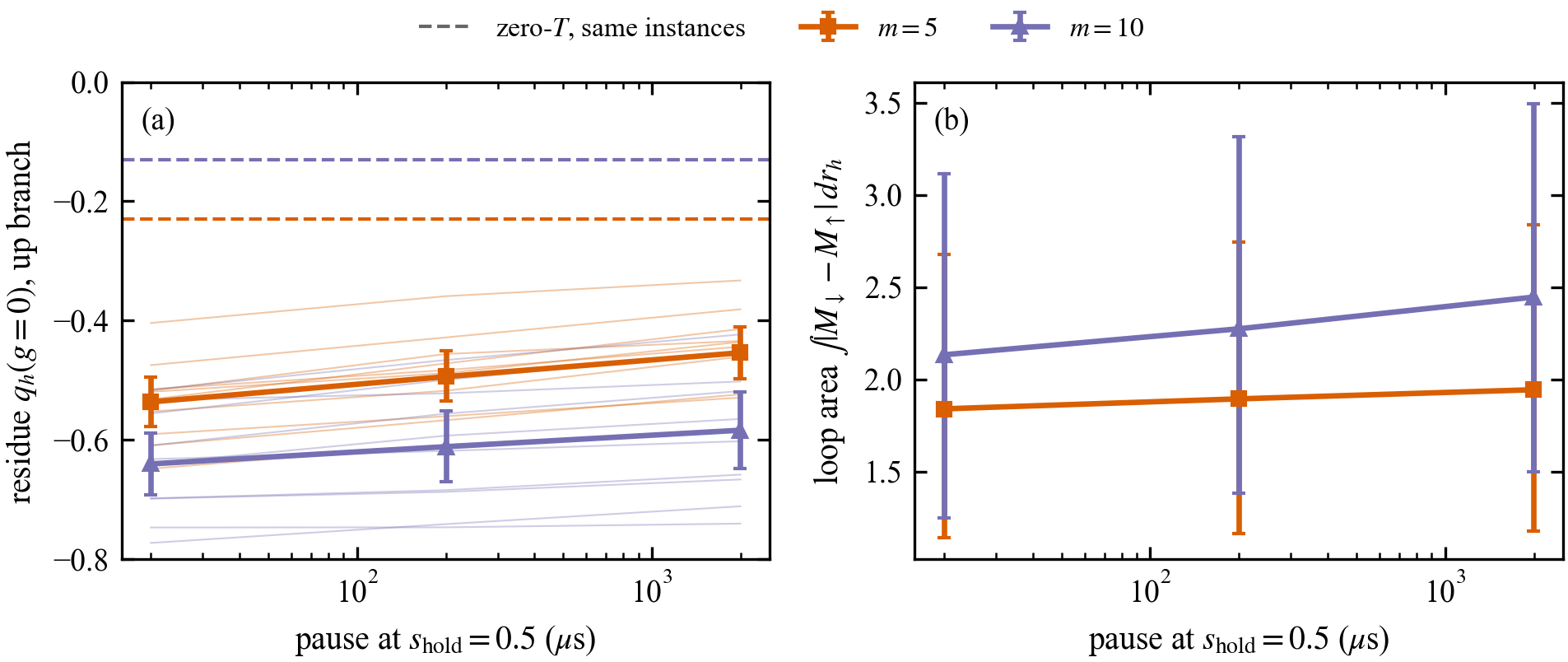}
\caption{Pause-duration test (\texttt{Advantage2\_system1}, working graph of 2026-12; \(s_\text{hold}=0.5\); \(m=5\) and 10, 10 instances each; 5 gauges \(\times\) 100 reads per point). (a) Residue \(q_h(g=0)\) on the up branch against the pause: thin lines, single instances; bold, mean with instance-bootstrap 95\% CI; dashed, zero-temperature dynamics on the same instances. (b) Loop area on the matched \(r_h\) axis.}
\label{fig:pause}
\end{figure*}

The residue decreases in magnitude with the pause in all 10 instances at both densities (Fig.~\ref{fig:pause}a). At \(m=5\), \(q_h(g=0)=-0.54\) [\(-0.58\), \(-0.50\)], \(-0.49\) and \(-0.45\) [\(-0.50\), \(-0.41\)] at 20, 200 and 1996~\(\mu\)s; at \(m=10\), \(-0.64\) [\(-0.69\), \(-0.59\)], \(-0.61\) and \(-0.58\) [\(-0.65\), \(-0.52\)]. The mean slope against \(\log_{10}\) of the pause is \(+0.041\) [0.037, 0.046] per decade at \(m=5\) and \(+0.028\) [0.019, 0.038] at \(m=10\) (instance bootstrap, \(n=10\)). The zero-temperature values on the same instances are \(-0.23\) and \(-0.13\). At the longest pause the device allows, the hardware therefore retains about twice (\(m=5\)) and four and a half times (\(m=10\)) as much as zero-temperature dynamics. Closing the gap at these rates would take more than five further decades of pause duration at \(m=5\) and more than ten at \(m=10\); three pause durations do not test whether the dependence stays logarithmic. The loop area changes little with the pause (1.84 to 1.94 at \(m=5\), 2.13 to 2.45 at \(m=10\), with overlapping CIs; Fig.~\ref{fig:pause}b).

The pre-registered rule called freeze-out supported if the slope's CI excluded zero, and metastability supported if it lay inside \(\pm0.05\) per decade. The two criteria were not mutually exclusive, and both are met at both densities. We therefore do not report a verdict from the rule. What the data show is a small, consistent relaxation with pause duration on top of a residue that does not relax within 2~ms. A decrease with pause duration agrees with pausing experiments on earlier processors, in which relaxation slows steeply as the pause is moved later in the anneal \cite{ref26}, and with a preprint reporting that longer exposure to the transverse field erases more of a programmed initial state on \texttt{Advantage2\_system1} \cite{ref28}. Our data show that the relaxation needed to reach the zero-temperature residue is not completed within the longest pause the device allows. The zero-temperature endpoint is the fully locally relaxed classical state, not the equilibrium of the device at its finite temperature and transverse field, so what the data establish is a persistent deviation from fully relaxed classical dynamics over the accessible time range. Whether it would be completed at longer pauses, or whether the residue is a metastable state that zero-temperature single-spin dynamics misses, they do not decide.

\textbf{Classical rotor dynamics (exploratory).} To ask whether this behaviour needs a quantum explanation, we simulated the pause test with spin-vector Monte Carlo (SVMC) \cite{ref29} and its transverse-field variant SVMC-TF \cite{ref30}, classical rotor models driven by the published \texttt{Advantage2\_system1} schedule, on each instance as embedded on the hardware (\S\ref{methods}). The time scale of the classical dynamics (1, 10 or 100 sweeps per \(\mu\)s) and the temperature (20~mK, the published qubit temperature, or 12~mK) are free parameters and were scanned. The simulation was designed after the hardware data had been analysed. Across the 12 settings per density, the residue at a 20~\(\mu\)s pause lies between \(-0.46\) and \(-0.73\), far from the zero-temperature values as on the hardware. In 20 of the 24 density--setting pairs it decreases in magnitude with the pause, with a slope CI above zero (0.02--0.14 per decade). The setting closest to the hardware (SVMC, 100 sweeps per \(\mu\)s, 12~mK) gives \(-0.57\), \(-0.51\) and \(-0.44\) at \(m=5\) and \(-0.67\), \(-0.62\) and \(-0.55\) at \(m=10\) at the three pauses, within 0.03 (root mean square) of the hardware at both densities, but with slopes of 0.063 and 0.057 per decade, about 1.5 and 2 times the hardware's. No setting matches the slopes at both densities, and at 1 sweep per \(\mu\)s SVMC-TF does not change monotonically with the pause. A classical rotor model with the device's schedule therefore reproduces the size of the excess residue and the sign and order of magnitude of its relaxation. The hardware result does not require a quantum explanation; the simulation does not show that the device behaves classically. Classical models, including this rotor model, have failed other observables on an earlier D-Wave processor \cite{ref37}, so the conclusion is limited to this residue.

\textbf{Out-of-sample test of the rotor model (pre-registered).} The rotor model was tuned on one observable, the residue. We froze its closest setting (SVMC, 100 sweeps per \(\mu\)s, 12~mK) and, refitting nothing, used it to predict a different observable under a different schedule, on an expanded ensemble that includes the pause-test instances (10 of the 30 per density at \(m=5\) and 10): the Stage 2 loop area of \S\ref{results-3-4} (October 2026, 30 instances per density, each density at its own Stage 2 pause point and duration; \S\ref{methods}). The primary test was \(m=10\), whose Stage 2 pause point (\(s_\text{hold}=0.3\)) has the strongest transverse field (\(A/B=0.72\), against 0.074 at \(s_\text{hold}=0.5\)). The model, the decision rule (pass if the SVMC mean lies inside the hardware's 95\% CI) and the analysis script were committed before any SVMC output existed. The model fails the primary test, narrowly: 2.87 [2.48, 3.23] against 3.47 [2.88, 4.06] on the hardware. It is also below the hardware at the other two densities (1.43 against 1.90 at \(m=5\), 0.61 against 1.08 at \(m=2\)). The SVMC/hardware ratios are 0.83 [0.75, 0.93], 0.75 [0.67, 0.81] and 0.57 [0.46, 0.71] at \(m=10\), 5 and 2, and SVMC is below the hardware in 22, 27 and 24 of 30 instances. At \(m=5\) and 10 it is further from the hardware than zero-temperature avalanche dynamics (Table~\ref{tab:matchedaxis}). It does rank the instances as the hardware does (Spearman \(\rho=0.82\) [0.64, 0.91], 0.91 [0.75, 0.97] and 0.61 [0.28, 0.83]). SVMC has no device bias (branch-symmetry violation 0.02--0.06, against 0.33--1.25 on the hardware). In a check made after the result, the instances at \(m=10\) where SVMC overshoots the hardware are those with the largest hardware bias: SVMC minus hardware correlates with the hardware's violation (\(\rho=0.45\), \(p=0.01\)), in line with the anticorrelation between bias and loop area at \(m=10\) (\S\ref{results-3-5}). There is no such correlation at \(m=2\) or 5 (\(|\rho|\le0.13\)). The frozen rotor model therefore predicts which instances have large loops but not how large they are, and it misses most at the sparsest network. It matches one hardware observable, the residue, and not a second. The failure does not show quantum dynamics either: Stage 2 was ungauged, the Stage 2 embeddings were not stored (SVMC used embeddings regenerated with the same call on the October 2026 working graph), and only one classical model family was tested.

On every time scale tested, the hardware's residue in the agreement with own lean, \(q_h\), at \(m\ge5\) exceeds the zero-temperature model's; in the average opinion the order is reversed (\S\ref{results-hwret}).

\subsection{Predictions for a hardware retraction experiment}\label{results-predict}

The existing protocol can run a retraction experiment directly. A three-segment \texttt{h\_gain\_\allowbreak schedule} (\(g\): \(+1\to-g_\text{mis}\to0\), then a correction scan in \(g>0\)) starts from voters' own convictions, partly reverses them (the misinformation), and retracts. The control is the same schedule with \(g_\text{mis}=0\). We computed the zero-temperature predictions (protocol S) on the 30 Stage 2 instances per density, before any such run, for \(g_\text{mis}\in\{0.1,0.2,0.3,0.5,0.75,1\}\) (Fig.~\ref{fig:hwqh}d). The residue in \(q_h\) at \(g=0\) relative to the control rises with \(g_\text{mis}\) and saturates. At \(g_\text{mis}=1\) it is 0.66 [0.60, 0.72], 0.40 [0.34, 0.48] and 0.18 [0.12, 0.25] at \(m=2\), 5 and 10, and every instance is corrected before \(g=1\) (\(g_c=0.15\), 0.21, 0.18). On this axis the density dependence of the residue in \(q_h\) is opposite to that of protocol U. We traced the difference to the order parameter, not to the mechanism (an analysis made after these predictions; no QPU). Retraction to \(g=0\) removes every voter's conviction, leaving \(H(\mathbf{s})=-\sum J_{ij}s_is_j\), which is symmetric under \(\mathbf{s}\to-\mathbf{s}\). On the way from \(g=+1\) to 0 the control state approaches a consensus that grows with density (\(|M|=0.25\), 0.51 and 0.86 at \(m=2\), 5 and 10), and this consensus erases the pattern of individual leans (\(q_h=0.33\), 0.22 and 0.09). The memory of the reversal is then carried by the consensus rather than by the lean pattern. After a full reversal (\(g_\text{mis}=1\)), the average opinion of the retracted state differs from the control's by \(|\Delta M|=0.51\) [0.39, 0.63], 0.96 [0.73, 1.18] and 1.13 [0.85, 1.41] at \(m=2\), 5 and 10, because dense networks often end in a consensus of the opposite sign. In \(M\), the order parameter of protocol U, the memory therefore grows with density in both protocols. A shallow reversal (\(g_\text{mis}=0.3\)) does not move the dense network's consensus (overlap of the retracted and control states 0.86 at \(m=10\), \(|\Delta M|=0.08\)). A hardware retraction run should therefore record \(M\) as well as \(q_h\); the existing protocol stores both.

A uniform misinformation field, as in protocol U, cannot be swept with \texttt{h\_gain\_\allowbreak schedule}, which scales every programmed field at once. Section~\ref{results-hwret} reports the hardware run.

\subsection{Hardware retraction experiment}\label{results-hwret}

\begin{figure*}[tp]
\includegraphics[width=\linewidth]{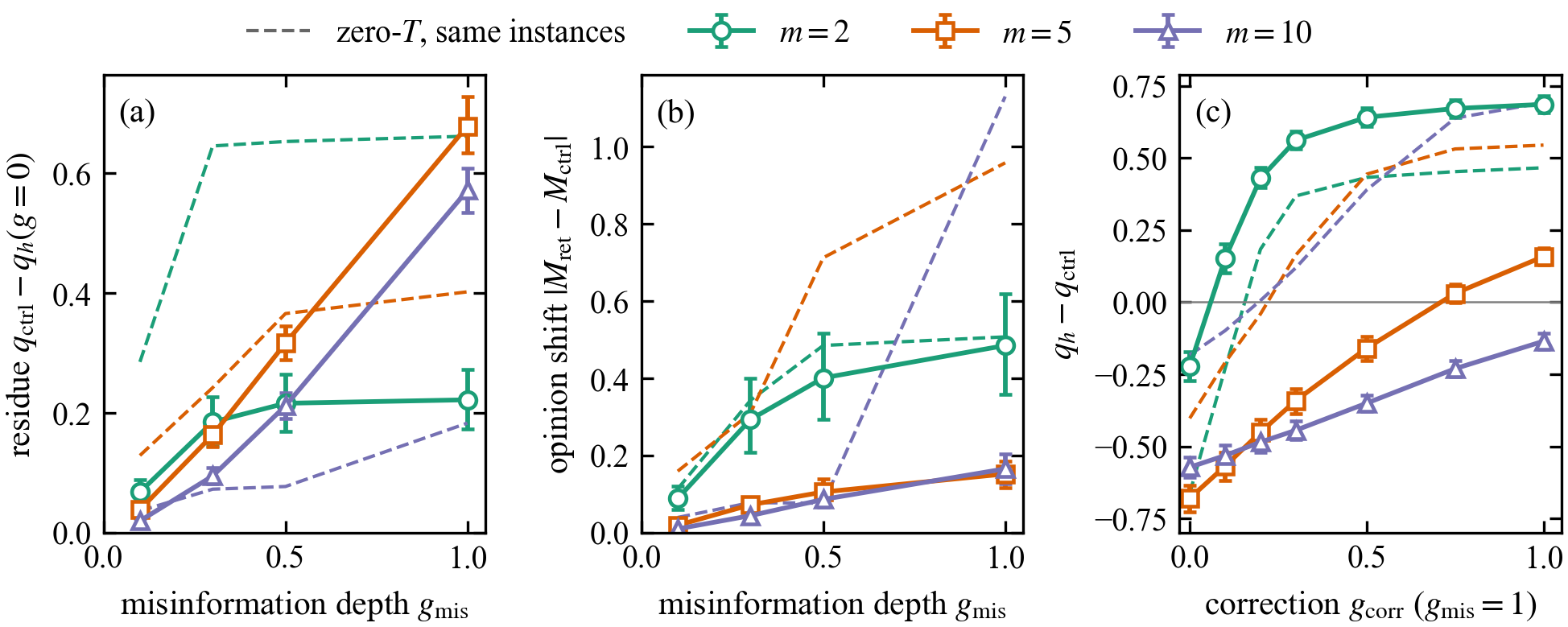}
\caption{Hardware retraction experiment (\texttt{Advantage2\_system1}, 2026-12-27; \(s_\text{hold}=0.5\), three 20~\(\mu\)s gain segments; 30 Stage 2 instances per density; 5 gauges \(\times\) 100 reads per point). Solid lines with open symbols, hardware mean with instance-bootstrap 95\% CI; dashed, zero-temperature protocol S on the same instances. (a) Residue in the agreement with own lean, \(q_\text{ctrl}-q_h\) at \(g=0\), against the depth of the misinformation reversal. (b) Shift in the average opinion, \(|M_\text{ret}-M_\text{ctrl}|\). (c) Correction after a full reversal: \(q_h(g_\text{corr})-q_\text{ctrl}\); the state is corrected where the curve reaches zero.}
\label{fig:hwret}
\end{figure*}

This is a random-field reversal and retraction, complementary to the uniform-field protocol U, not an implementation of it: the misinformation reverses each voter's own conviction, \(h_i\to-g_\text{mis}h_i\), instead of pushing everyone in one direction. We ran it on \texttt{Advantage2\_system1} on 2026-12-27 (533~s of QPU access time; \S\ref{methods}). The design, the zero-temperature predictions at every design point, four hypotheses with decision rules whose outcomes cannot overlap, and the analysis script were committed before any data were taken. Each anneal pauses at \(s_\text{hold}=0.5\), and during the pause the gain follows three linear segments of 20~\(\mu\)s: \(+1\to-g_\text{mis}\to0\to g_\text{corr}\). The control is \(+1\to0\to0\to0\), with the same duration. All 30 Stage 2 instances per density were run, each point with the same 5 spin-reversal gauges \(\times\) 100 reads, so that control and retracted runs share any static bias. Two control replicates differ by 0.001--0.004 in \(q_h\). Results are in Fig.~\ref{fig:hwret}, with instance-bootstrap 95\% CIs (\(n=30\)).

\textbf{Pre-registered outcomes.} A retraction leaves a residue at every density (H1 supported): at \(g_\text{mis}=1\) it is 0.22 [0.17, 0.27], 0.68 [0.63, 0.73] and 0.57 [0.53, 0.61] at \(m=2\), 5 and 10. It grows with the depth of the reversal (H2 supported; mean per-instance Spearman \(\rho=0.70\) [0.56, 0.83] at \(m=2\), and 1.00 in every instance at \(m=5\) and 10; Fig.~\ref{fig:hwret}a). At \(m=5\) and 10 it exceeds the zero-temperature residue on the same instances, as the earlier hardware \(q_h\) data predicted (H3 supported). The paired differences are \(+0.28\) [0.22, 0.34] and \(+0.39\) [0.30, 0.47], against zero-temperature residues of 0.40 and 0.18. At \(m=2\), where no direction was predicted, the hardware residue is smaller, by 0.44 [0.37, 0.50]. The density ordering of the zero-temperature residue (largest at \(m=2\)) is therefore not reproduced. The shift in the average opinion after a full reversal is 0.49 [0.36, 0.62], 0.15 [0.12, 0.19] and 0.17 [0.13, 0.21] at \(m=2\), 5 and 10, against 0.51, 0.96 and 1.13 at zero temperature (Fig.~\ref{fig:hwret}b). It is smaller at \(m=10\) than at \(m=2\), so the prediction that it grows with density is contradicted (H4; difference \(-0.32\) [\(-0.46\), \(-0.19\)]). All nine verdicts are unchanged with Bonferroni-corrected intervals.

\textbf{Where the difference comes from} (descriptive, not pre-registered). The residue is the difference between two arms, so we looked at each arm separately. The hardware's retracted states are close to the zero-temperature ones at \(m=5\) (\(q_h=-0.21\) against \(-0.18\)) and less reversed at \(m=10\) (\(+0.06\) against \(-0.10\)). The controls differ more. Relaxed from \(g=+1\) to \(g=0\) without misinformation, the hardware keeps most of the voters' leans (\(q_\text{ctrl}=0.47\) and 0.63 at \(m=5\) and 10, against 0.22 and 0.09) and does not move towards the consensus that removes them at zero temperature (\(|M_\text{ctrl}|=0.18\) at both densities, against 0.51 and 0.86). The consensus mechanism of \S\ref{results-predict}, which carries the zero-temperature memory into \(M\) on dense networks, therefore does not operate on the hardware within the pause. The memory stays in the pattern of individual leans, which is why the residue in \(q_h\) is large and the shift in \(M\) small at \(m\ge5\). This is the same failure to relax at \(g=0\) that \S\ref{results-hwqh} and \S\ref{results-pause} found on the up branch of the loops, now seen in a different protocol. A small average opinion could also come from reads that alternate between the two consensus states. The runs stored the mean spin vector \(\langle s_i\rangle\) of each point, not single reads, so \(\langle|M|\rangle\) is not available, but the mean spin vector excludes this alternative. In a mixture of the two consensus states every voter has the same \(\langle s_i\rangle\), so the mean of \(|\langle s_i\rangle|\) equals \(|\langle M\rangle|\) and \(|q_h|\) cannot exceed \(|N^{-1}\sum_i\mathrm{sign}(h_i)|\). In the hardware controls at \(m=5\) and 10, the mean of \(|\langle s_i\rangle|\) is 0.88 and 0.91 against \(|\langle M\rangle|=0.18\), and \(q_h\) exceeds the consensus bound (0.06--0.08) in 30 of 30 instances at both densities (post hoc). The mean spin vector also fixes the expected distance of a read from the majority configuration \(s_i^*=\mathrm{sign}\langle s_i\rangle\): the expected normalised Hamming distance is exactly \(\tfrac12(1-N^{-1}\sum_i|\langle s_i\rangle|)\). It is 0.06 and 0.046 for the controls at \(m=5\) and 10 (0.16 at \(m=2\); 0.15 and 0.14 for the retracted states at \(m=5\) and 10). The reads are thus close, on average, to a single mixed configuration that follows the voters' leans. The field-weighted alignment \(Q_h=N^{-1}\sum_ih_is_i\), the observable conjugate to the swept gain, gives the same picture (Supplemental Fig.~S3): residues of 0.31, 1.04 and 0.87 at \(m=2\), 5 and 10 on the hardware against 0.92, 0.59 and 0.27 at zero temperature (mean \(|h_i|=1.12\); controls 0.15, 0.70, 0.90 against 0.47, 0.31, 0.14). At \(m=2\) the hardware's control and retracted states both lie closer to \(q_h=0\) than at zero temperature (0.10 and \(-0.12\), against 0.33 and \(-0.33\)).

\textbf{Correction and pause length} (descriptive). A full reversal is corrected, in the sense that \(q_h\) returns to the control's value, by \(g_\text{corr}=1\) in 30, 29 and 2 of 30 instances at \(m=2\), 5 and 10. At zero temperature every instance is corrected, by \(g_\text{corr}\approx0.2\) (Fig.~\ref{fig:hwret}c). At \(m=10\) the threshold is the hardware's own control, which keeps more of the leans than the zero-temperature control. On the hardware, then, a correction as strong as the voters' own convictions does not restore the control's alignment on the densest networks. The corrected state is read out with the correction field on (\(g_\text{corr}>0\)), whereas the control is read at \(g=0\); the experiment had no final segment \(g_\text{corr}\to0\). These counts measure recovery of the control's \(q_h\) under the correction, not restoration of the population after the correction is removed, which remains untested on the hardware. Lengthening every segment from 20 to 200~\(\mu\)s lowers the residue at \(g_\text{mis}=1\) by 0.065 [0.037, 0.097] at \(m=2\) and 0.063 [0.046, 0.080] at \(m=5\), and raises it by 0.022 [0.010, 0.033] at \(m=10\). The control's \(q_h\) falls by 0.03--0.06 at all three densities. A tenfold longer pause thus changes the residue by about a tenth of its size, as in the pause-duration test.

\textbf{Frozen classical rotor model on the retraction experiment} (post hoc). We ran the rotor model of the out-of-sample test (SVMC, 100 sweeps per \(\mu\)s, 12~mK, unchanged) on all 20 design points of every instance, on the embeddings the hardware used, with 100 reads per point. The script was committed before its output, but after the hardware data had been analysed, and no parameter was adjusted. Three outcomes were possible: the model reproduces the hardware, reproduces the zero-temperature dynamics, or neither. Table~\ref{tab:svmcret} gives the result. At \(m=5\) and 10 the model closely reproduces the principal retraction observables, on the side of the hardware, not of the zero-temperature dynamics. It keeps the voters' leans in the control, does not form a consensus, and leaves a large residue in \(q_h\) and \(Q_h\) with a small shift in \(M\). Paired over instances, the hardware--SVMC differences are at most 0.05 in these observables, against hardware--zero-temperature differences of 0.25--0.96. Several are nonetheless resolved from zero (Table~\ref{tab:svmcret}), so the agreement is close, not exact; overlapping intervals show compatibility, not equivalence. The model follows the hardware's dose response at every \(g_\text{mis}\) to within 0.04, and it fails to correct a full reversal at \(m=10\) as the hardware does (3 of 30 instances against 2). Across instances its residue correlates with the hardware's (Spearman 0.89 and 0.90), so the agreement is not restricted to ensemble averages. At \(m=2\) it lies between the two references but much closer to the hardware: residue 0.32 [0.27, 0.37] against 0.22 on the hardware (paired difference \(-0.09\) [\(-0.13\), \(-0.06\)]) and 0.66 at zero temperature. Single reads are available here. The per-read \(\langle|M|\rangle\) of the SVMC controls is 0.19 and 0.16 at \(m=5\) and 10, so the model also does not reach a consensus read by read. Two clear departures remain. The rotor states are less sharp than the hardware's (mean \(|\langle s_i\rangle|\), Table~\ref{tab:svmcret}), and the longer pause raises the residue at \(m=10\) by 0.064 against the hardware's 0.022 (same sign at every density). Finite-rate classical rotor dynamics are therefore sufficient to account for the hardware's retraction behaviour on the denser networks, including the absence of consensus and the failed correction. The comparison does not identify the microscopic relaxation mechanism, and it neither establishes nor excludes a role for quantum dynamics.

\begin{table*}[tp]
\tablefit
\caption{Retraction experiment: hardware, frozen SVMC and zero-temperature dynamics on the same 30 instances per density (means; residues at \(g_\text{mis}=1\)). \(\Delta\) is the paired hardware \(-\) SVMC difference with its instance-bootstrap 95\% CI. Zero-temperature dynamics give one configuration per instance, so \(|\langle s_i\rangle|=1\); \(\rho_\text{hw,SVMC}\) is the Spearman correlation of the per-instance residues.}
\begin{adjustbox}{max width=\linewidth}
\begin{tabular}{l@{\hspace{1em}}rrr@{\hspace{0.8em}}l@{\hspace{1.5em}}rrr@{\hspace{0.8em}}l}
\toprule
 & \multicolumn{4}{c}{\(m=5\)} & \multicolumn{4}{c}{\(m=10\)} \\
observable & hardware & SVMC & zero-\(T\) & \(\Delta\) [95\% CI] & hardware & SVMC & zero-\(T\) & \(\Delta\) [95\% CI] \\
\midrule
Control \(q_h\) & 0.47 & 0.45 & 0.22 & \(+0.02\) [\(+0.01\), \(+0.03\)] & 0.63 & 0.61 & 0.09 & \(+0.02\) [\(+0.01\), \(+0.03\)] \\
Control \(|M|\) & 0.18 & 0.17 & 0.51 & \(+0.01\) [\(-0.01\), \(+0.03\)] & 0.18 & 0.15 & 0.86 & \(+0.04\) [\(+0.02\), \(+0.05\)] \\
Residue in \(q_h\) & 0.68 & 0.69 & 0.40 & \(-0.01\) [\(-0.03\), \(+0.01\)] & 0.57 & 0.61 & 0.18 & \(-0.03\) [\(-0.05\), \(-0.02\)] \\
Residue in \(Q_h\) & 1.04 & 1.05 & 0.59 & \(-0.02\) [\(-0.04\), \(+0.01\)] & 0.87 & 0.92 & 0.27 & \(-0.05\) [\(-0.08\), \(-0.03\)] \\
Shift \(|\Delta M|\) & 0.15 & 0.14 & 0.96 & \(+0.02\) [\(-0.02\), \(+0.05\)] & 0.17 & 0.18 & 1.13 & \(-0.01\) [\(-0.05\), \(+0.02\)] \\
Control \(\overline{|\langle s_i\rangle|}\) & 0.88 & 0.81 & 1 & \(+0.07\) [\(+0.05\), \(+0.08\)] & 0.91 & 0.82 & 1 & \(+0.09\) [\(+0.08\), \(+0.10\)] \\
Corrected, \(g_\text{corr}=1\) & 29/30 & 30/30 & 30/30 & & 2/30 & 3/30 & 30/30 & \\
Residue \(\rho_\text{hw,SVMC}\) & \multicolumn{4}{c}{0.89} & \multicolumn{4}{c}{0.90} \\
\bottomrule
\end{tabular}
\end{adjustbox}
\label{tab:svmcret}
\end{table*}

\section{Discussion}\label{discussion}

Our results reveal three distinct aspects of misinformation persistence in a disordered interacting system. First, antagonistic ties reduce the persistence of the average opinion after a retraction, an effect that weaker net collective reinforcement is sufficient to explain, yet they increase the microscopic rearrangement, invisible to the average opinion, that a correction leaves behind. Second, a correction that brings the average opinion back to its starting value while it is applied does not recover the original microscopic configuration, and on dense networks its removal produces an overshoot. Third, under random-field reversal and retraction on the denser networks, zero-temperature dynamics and the annealer keep the memory in different observables: mainly in the collective magnetisation, and in the alignment of individual opinions with their convictions, respectively. Finite-rate classical rotor dynamics closely reproduce the annealer's behaviour. Together, these findings show that the persistence, location and recoverability of memory depend not only on the structure and strength of the interactions but also on the dynamics, and on the observable used to judge recovery. Recovering a macroscopic observable does not imply recovering the microscopic state.

\textbf{Macroscopic persistence and microscopic rearrangement.} The persistent share \(P\) of a retracted uniform field is largest in dense, weakly convinced, mostly friendly networks (\S\ref{results-cie}). Raising the density raises both the number of ties and the net reinforcement each voter receives, so the density dependence is not separated here from the total coupling strength; the network-family controls separate the effect of the degree distribution at a fixed number of ties. The voters who keep a retracted claim are those with weak convictions, held by their neighbours against their own lean; where degrees vary, they are the best connected, but persistence does not require hubs. Antagonistic ties reduce \(P\), and controls at matched mean coupling show that weakening the net reinforcement between voters is sufficient to explain this; frustration is not required. The same ties act in the opposite direction on a second measure of memory. The rearrangement hidden from the average after a correction, \(d_\text{hidden}\), rises from 0.00 at \(\alpha=0.05\) to 0.08 at \(\alpha=0.5\) (\(m=10\)). The two measures refer to different stages of the protocol: \(P\) is measured after the retraction, \(d_\text{hidden}\) after the correction has been applied and released. A population with more antagonistic ties thus keeps less of a retracted claim in its average opinion, while a correction leaves more of its individual opinions reshuffled. The review that motivated \S\ref{results-cie} expects the continued influence effect to need explicit memory kernels \cite{ref21}. In the calibrated RFIM it appears without one: its size is set by quantities the model already contains, the density of social ties, the strength of convictions and the fraction of antagonistic ties, and the decay \(\rho(t)\) of Fig.~\ref{fig:cie}d, which plays the role of a memory kernel, is an output, not an input.

\textbf{Correction without microscopic recovery.} A counter-field of about a sixth to a quarter of the misinformation's strength brings the average opinion back to its starting value while it acts. Once it is released, 7--12\% of voters are in a different state from the one they started in, and about 3\% of the population is rearranged without any trace in the average. On the densest networks the average itself overshoots, ending beyond its starting point in the direction of the correction. Judged by the average opinion, a correction can therefore look complete, or even excessive, while the population has not returned to its original configuration. Experiments on individuals show a related split between a corrected belief and its lingering effect on attitudes \cite{ref34}. That a macroscopically recovered state can differ microscopically is known in disordered magnets: return-point memory fails in random Ising antiferromagnets from some starting states \cite{refDeutsch}, microscopic memory in disordered magnetic films is partial and imperfect \cite{refPierce}, and in a nonreciprocal random-field model a minor loop can close macroscopically while individual spins do not return \cite{refWuLiu}. What the present model adds is the dependence on antagonistic ties in a reciprocal binary network: the ties that lower the persistence of the average raise the rearrangement hidden from it.

\textbf{Dynamics-dependent memory and classical--hardware agreement.} On the matched axis, the hardware reproduces zero-temperature RFIM hysteresis in direction and, for the two denser networks, in magnitude to within a factor of about two at every pause point tested. The loops are above a measured noise floor, consistently oriented in the field overlap and not removed by spin-reversal gauges. Combined with the classical anchor of \S\ref{results-3-1}, this places the model's calibration point (\(m=10\), \(r_h\approx1\)) where avalanche-driven lock-in sets in. The sparsest networks differ in a way the Bethe-lattice theory explains for the zero-temperature model \cite{ref16}; the hardware still shows a loop there, which depends strongly on where the anneal is paused and is most plausibly dynamical. The retraction experiment (\S\ref{results-hwret}) shows continued influence on the device itself: at the two denser densities more of it than zero-temperature dynamics in the agreement with own leans, and less in the average opinion. At zero temperature a dense network that loses its convictions falls into a consensus, and the memory of the reversal is carried by the sign of that consensus. The hardware does not reach the consensus within the pause and keeps the memory in individual leans. The zero-temperature model and the device therefore store the memory differently at the same couplings, so where it is stored depends on the dynamics, not on the couplings alone. A classical rotor model at finite annealing rate, run unchanged, closely reproduces the device's behaviour at \(m=5\) and 10 (Table~\ref{tab:svmcret}), although it underestimates the October loop areas (\S\ref{results-pause}). Finite-rate classical dynamics are therefore sufficient to reproduce the principal hardware observations. This does not show that the hardware operates classically, and the microscopic relaxation mechanism on the device is not identified. The hardware is used throughout as a programmable simulator of a fixed Ising Hamiltonian, checked against classical references, and no quantum advantage is claimed: the instances (\(N=90\)) are classically tractable and no runtime comparison was made. An advantage claim would need a separate study, with larger instances, a defined task and timing against the best classical methods. The same stance is taken in recent reverse-annealing work on Advantage2 and Advantage\_system6.4 processors, which reproduces the device output with classical reference models \cite{ref6}. Using the annealer as a simulator also avoids the encoding problems that arise when an agent-based process is translated into an optimisation problem \cite{ref7}.

\textbf{Implications for misinformation and collective behaviour.} Whether a retracted claim survives as a shifted majority or as scattered individual beliefs is, in this model, a question about dynamics, and the answer determines what a measurement of recovery can see. In the model, a measurement that tracks only aggregate opinion can register a retraction or a correction as successful while many individual opinions have changed. Within the limits of a stylised model, the results suggest measuring recovery at the individual level, and they identify where persistence should be largest: dense, mostly friendly networks of weakly convinced, well-connected people. Ising heat-bath dynamics has been found to describe opinion updates inferred from a year of online social-network data \cite{refAchitouv}, which supports kinetic Ising models as a description of such populations. The model shows that such persistence follows from social coupling alone; it does not show that the cognitive mechanisms studied in psychology \cite{ref24,ref25} reduce to it. Two of the predictions have no published empirical test that we could find (literature search of December 2026): that antagonistic ties lower the persistence of misinformation, through the weaker net reinforcement they imply (C3), and that a correction of about a sixth to a quarter of the misinformation's strength brings the average opinion back to its starting value but does not restore the population (C4). Both could be tested in experiments that vary the sign of ties and the strength of the correction and that record individual as well as aggregate opinions.

\section{Limitations}\label{limitations}

\begin{itemize}
\item \textbf{Pause point.} The hardware/zero-\(T\) ratio depends on the pause point (0.54--1.41 at \(m=5\) and 10 across the settings tested, 0.12--1.93 at \(m=2\)), so agreement in magnitude holds to within about a factor of two for the denser networks only. At the common setting \(m=5\) and \(m=10\) are not separable; only the smallest loop at \(m=2\) is robust.
\item \textbf{Settings were selected for maximal loop area in Stage 2.} The selection biases the Stage 1 areas upwards (Supplemental Sec.~S2). The follow-up at a common, unselected setting gives the unbiased comparison.
\item \textbf{Follow-up size.} The follow-up has 10 realisations per density, and the gauge test 9 instances, only one of them at \(m=5\).
\item \textbf{Order parameter.} Stage 1 and 2 stored \(M\) only. \(q_h\) is available for the follow-up; there all loops share one orientation, whereas the signed \(M\) area of Stage 2 is negative in 19, 25 and 24 of 30 instances at \(m=2\), 5 and 10 because \(M\) responds through each instance's net field.
\item \textbf{The swept axis is signed conviction.} It runs through zero (\(g<0\) reverses every voter's lean), not conviction strength alone.
\item \textbf{Unexplored dimensions.} Only the conviction-strength loop (B1) was run, on one processor (\texttt{Advantage2\_system1}); whether the results hold on other processors is not known. Gauges were used only in the follow-up, and alternative embeddings were not tested.
\item \textbf{Bias and loop size at \(m=10\).} In Stage 2 the loop area and the branch-symmetry violation are anticorrelated at \(m=10\) only (\(\rho=-0.61\)); the cause is not identified, and a gauged re-run at the Stage 2 setting (\(s_\text{hold}=0.3\), 100~\(\mu\)s) would test whether the bias suppresses the loop.
\item \textbf{Continued influence is classical and zero-temperature.} Protocol U was not run on hardware, because \texttt{h\_gain\_\allowbreak schedule} cannot add a uniform field without scaling every conviction with it. The finite-temperature check uses Metropolis dynamics at three temperatures, up to 2000 sweeps, at one cell. Network size (\(N=60\)--300) and network family (random-regular, Erd\H{o}s--R\'enyi, configuration model, at \(N=90\)) were varied for protocol U only. The model has no channel for belief regression: in experiments, belief in a retracted claim drifts back towards it over one to three weeks \cite{ref35}, and the effects of fact-checks are gone in later panel waves \cite{ref36}, whereas here, at finite temperature, the retained misinformation decays. Reproducing that would need a memory of the claim beyond the metastable state, such as the familiarity effects of Ref.~\cite{ref35} or the memory kernels of Ref.~\cite{ref21}.
\item \textbf{The hardware \(q_h\) comparison is post hoc} and uses the 10 follow-up instances per density at one setting. The pause-duration test (\S\ref{results-pause}) was designed after it.
\item \textbf{Pause-duration test.} Its pre-registered decision rule had overlapping criteria, both of which the data meet, so no verdict is drawn from it. It covers three pause durations (20--1996~\(\mu\)s, the longest the solver allows at this setting), one pause point and two densities. It ran on the processor's working graph of December 2026, on new embeddings, whereas the follow-up ran on the October 2026 graph without gauges; the two are not pooled (at 20~\(\mu\)s, \(m=5\): \(-0.54\) against \(-0.60\)).
\item \textbf{Classical rotor control.} The SVMC comparison with the pause test is exploratory: designed after the hardware data, with two free parameters scanned on a coarse grid, 100 reads per point and the 10 pause-test instances per density. The out-of-sample test on the Stage 2 loops was pre-registered, but it used regenerated embeddings (the Stage 2 embeddings were not stored), 100 reads per point against the hardware's 500, and one frozen setting; its link between the SVMC miss and the device bias at \(m=10\) was found after the result. The SVMC run on the retraction experiment was post hoc, at the same frozen setting with 100 reads per point. It tests one classical model family; other classical models, and open-system quantum simulation, were not tried. On an earlier processor the same model family did not match other observables \cite{ref37}.
\item \textbf{Embedding grows with density.} Mean chain length rises from 1.4 at \(m=2\) to 3.4 and 4.7 physical qubits at \(m=5\) and 10. Part of the hardware's density dependence, including its excess retention at \(m\ge5\), could therefore come from chain dynamics, the effective rescaling of the problem energy by the chain couplings, or relaxation that differs with chain length. Small chain-break fractions do not exclude these effects, and the embedding was not varied independently of density.
\item \textbf{Hardware retraction experiment.} One processor, one pause point (\(s_\text{hold}=0.5\)), segment durations of 20 and 200~\(\mu\)s only, signed-conviction reversal only (no uniform field), and Stage 2 instances only. The arm-by-arm decomposition, the correction counts and the pause-length comparison are descriptive. The correction criterion uses the hardware's own control as the target, which is higher at \(m\ge5\) than the zero-temperature one. The embeddings are those of the pause test for 20 of the 90 instances and new for the rest, all on the December 2026 working graph, so the run is not pooled with the October Stage 2 data.
\item \textbf{Starting state.} Protocol U starts from own leans relaxed at zero field, a metastable state, not the ground state.
\item \textbf{Field range.} At \(m=10\) the loop does not close within the field range the solver allows (\(R_\text{max}\approx2.6\)), so its area is a lower bound. Where a loop does not close, the area measures the separation of the two branches over the accessible field range, not a complete hysteresis cycle.
\end{itemize}

\section{Methods}\label{methods}

See the Supplemental Material at the end of this document for the hardware feasibility pilot (Sec.~S1), the Stage 1 exploration of pause point and duration with its selection effect (Sec.~S2, Table~S1), and figures of the post hoc controls (Sec.~S3, Figs.~S1--S3).

\textbf{Software.} \texttt{dwave-system} 1.33.0, \texttt{minorminer} 0.2.19, \texttt{dimod} 0.12.21, \texttt{dwave-neal} 0.6.0 (classical SA), \texttt{networkx} 3.2.1, \texttt{numpy} 2.0.2, \texttt{scipy} (statistical tests) --- identical versions to the companion hardness study. Embedding \texttt{random\_seed} values are derived with \texttt{numpy} \texttt{SeedSequence} from the realisation index, the density and a stream tag unique to this experiment, so no seed is shared with the companion studies.

\textbf{Annealing schedule at the pause point.} \texttt{anneal\_schedule} pauses the anneal at \(s_\text{hold}\), the normalised anneal fraction (\(s=0\) initial, \(s=1\) final). The device's instantaneous Hamiltonian is \(H(s)=-\tfrac12A(s)\sum_i\sigma_i^x+\tfrac12B(s)(\sum_ih_i\sigma_i^z+\sum_{ij}J_{ij}\sigma_i^z\sigma_j^z)\), with the transverse energy \(A(s)\) decreasing and the problem energy \(B(s)\) increasing over the anneal. In the annealing schedule that D-Wave publishes for \texttt{Advantage2\_system1} (standard-anneal spreadsheet 09-1312A-N, accessed 2026-12-25), \(A(s)=B(s)\) at \(s=0.266\) (2.30~GHz). At the three pause points, \(A/B=0.72\) (\(s=0.3\); \(A=1.89\), \(B=2.62\)~GHz), 0.074 (\(s=0.5\); 0.37 and 5.04~GHz) and 0.0014 (\(s=0.7\); 0.012 and 8.36~GHz). The published single-qubit freeze-out point of this processor is \(s=0.684\), so the pause at \(s_\text{hold}=0.7\) lies beyond it. In Stage~1 the setting with the largest loop moved to earlier pause points, where the transverse energy is larger, as density increased (\(s_\text{hold}=0.7\), 0.5 and 0.3 at \(m=2\), 5 and 10). These schedule values describe the processor as published in December 2026; whether the schedule was the same in October 2026 is not stated by the vendor.

\textbf{B1 protocol.} \(h\) is programmed at \(R_\text{max}\cdot h_i^0\) (the largest magnitude needed for the full gain sweep), with \(R_\text{max}\) computed per instance as the largest value keeping \(\max|R_\text{max}\cdot h_i^0|\) within the solver's \(h_\text{range}\) with a 2\% safety margin (varies \(\approx2.5\)--2.7 across instances, depending on the random ``angry''-subsample draw). Each measurement point is its own submission: \texttt{h\_gain\_\allowbreak schedule} ramps linearly from the branch's own starting gain (\(-1\) for the up branch, \(+1\) for the down branch) to that point's target gain, during a pause at \(s_\text{hold}\) (\texttt{anneal\_schedule}); 60 points per loop (30 up, 30 down), 500 reads/point. Settings chosen by Stage 1, used in Stage 2: \(m=2\) (\(s_\text{hold}=0.7\), 20\(\mu\)s pause), \(m=5\) (\(s_\text{hold}=0.5\), 100\(\mu\)s pause), \(m=10\) (\(s_\text{hold}=0.3\), 100\(\mu\)s pause).

\textbf{Follow-up protocol.} Same per-point protocol at \(s_\text{hold}=0.5\), 20 \(\mu\)s pause, realisations 0--9 of each density, one embedding per instance (stored), branches up, down and a replicate up, all of an instance's submissions sent asynchronously. Gauged runs use, per point, 5 independent random spin-reversal transforms \(s_i\to a_is_i\) (\(h_i\to a_ih_i\), \(J_{ij}\to a_ia_jJ_{ij}\)) of 100 reads each, undone before averaging. Each point stores \(M\), \(q_h\) and the mean spin vector. Mean chain-break fraction (fraction of chains broken per read, averaged over reads) 0.8\% (maximum 5.1\%).

\textbf{Pause-duration protocol.} Follow-up per-point protocol at \(s_\text{hold}=0.5\), 2~\(\mu\)s ramps, pauses of 20, 200 and 1996~\(\mu\)s (1996~\(\mu\)s is the solver's 2000~\(\mu\)s maximum anneal duration minus the ramps), realisations 0--9 at \(m=5\) and 10, up and down branches, 30 points each, 5 random spin-reversal gauges \(\times\) 100 reads per point; the three pause durations of a point use the same gauges and were submitted together. \texttt{Advantage2\_system1} on 2026-12-25, working graph with 4547 active qubits and 40,938 active couplers (it differs from the graph of the earlier runs; the follow-up embeddings were invalid on it for 18 of the 20 instances, so all were re-embedded). Mean chain-break fraction 0.6\% (maximum 4.0\%); 3600 points, 2198~s of QPU access time. Primary statistic: per instance, \(q_h\) at \(g=0\) on the up branch (linear interpolation between the two grid points next to 0) and its least-squares slope against \(\log_{10}\) of the pause; per density, the mean slope with a 10,000-resample instance bootstrap CI.

\textbf{Spin-vector Monte Carlo.} SVMC \cite{ref29} and SVMC-TF \cite{ref30} with energy
\begin{align*}E={}&-\tfrac12A(s)\sum_i\sin\theta_i\\&+\tfrac12B(s)\Big[g\sum_ih_i\cos\theta_i+\sum_{ij}J_{ij}\cos\theta_i\cos\theta_j\Big],\end{align*}
Metropolis updates of one rotor angle at a time at inverse temperature \(1/(k_BT)\) in GHz\(^{-1}\), \(A(s)\) and \(B(s)\) from the published \texttt{Advantage2\_system1} schedule. Each pause-test instance was embedded with its stored hardware embedding on the December 2026 working graph, as the solver's client library does by default: uniform-torque-compensation chain strength, the solver's automatic rescaling into \(h\in[-6,6]\), \(J\in[-1,1]\), and chains resolved by majority vote. Per point, \(s\) ramps from 0 to 0.5 in 2~\(\mu\)s at gain \(-1\) (up branch), the gain ramps linearly to its target during the pause, and \(s\) ramps from 0.5 to 1 in 2~\(\mu\)s; rotors start at \(\theta=\pi/2\) and are read out as \(\mathrm{sign}(\cos\theta)\). Only the two up-branch points next to \(g=0\) were simulated and interpolated to \(g=0\), as for the hardware. Grid: pauses 20, 200 and 1996~\(\mu\)s; 1, 10 and 100 sweeps per \(\mu\)s; 20 and 12~mK; SVMC and SVMC-TF; 100 reads per point; 720 cells (repository directory \texttt{p07\_hysteresis/\allowbreak svmc/}). Out-of-sample Stage 2 test: the frozen setting (SVMC, 100 sweeps per \(\mu\)s, 12~mK) on Stage 2 instances 0--29 of each density with the Stage 2 per-point protocol and settings (\(s_\text{hold}=0.7\), 0.5 and 0.3 and pauses of 20, 100 and 100~\(\mu\)s at \(m=2\), 5 and 10; 30 points per branch, up and down), embeddings regenerated with the Stage 2 call on the working graph of 2026-10-09, 100 reads per point, \(M\) as the observable, loop statistics from the function used for the hardware values. The script and decision rule were committed before any output (\texttt{svmc\_stage2\_prediction.py}).

\textbf{Retraction protocol.} Stage 2 instances 0--29 at \(m=2\), 5 and 10, \(h\) programmed at \(R_\text{max}h^0\) as in Stage 2; \texttt{Advantage2\_system1}, working graph of 2026-12-27, embeddings from the pause test where still valid and otherwise new (\texttt{minorminer}, seed = instance seed). Anneal: \(s\) from 0 to 0.5 in 2~\(\mu\)s at gain \(+1\), a pause of three linear gain segments of duration \(\tau\) (\(+1\to-g_\text{mis}\to0\to g_\text{corr}\)), then \(s\) to 1 in 2~\(\mu\)s at \(g_\text{corr}\). Per instance: control (\(g_\text{mis}=g_\text{corr}=0\), two replicates); retracted, \(g_\text{mis}\in\{0.1,0.3,0.5,1\}\), \(g_\text{corr}=0\); corrected, \(g_\text{mis}\in\{0.3,1\}\), \(g_\text{corr}\in\{0.1,0.2,0.3,0.5,0.75,1\}\); all at \(\tau=20~\mu\)s, plus control and \(g_\text{mis}=1\) at \(\tau=200~\mu\)s; 20 points, 1{,}800 in all. Each point: the same 5 random spin-reversal gauges \(\times\) 100 reads for every point of an instance, all points of an instance submitted together. Zero-temperature predictions: protocol S dynamics at the same points. Hypotheses H1--H4 (existence, dose response, hardware excess at \(m=5\) and 10, density ordering of \(|\Delta M|\)) with outcomes supported, contradicted or inconclusive according to the side of zero on which the 95\% instance-bootstrap CI (10{,}000 resamples) falls; committed before any data (repository directory \texttt{p07\_hysteresis/}, \texttt{qpu\_retraction.py}, \texttt{analyze\_retraction.py}). QPU access time 533~s against a solver estimate of 554~s; chain-break fraction below 0.5\%. Mean chain length 1.43, 3.43 and 4.68 physical qubits (maximum 5, 9 and 11; 113--153, 258--368 and 360--463 qubits per instance) at \(m=2\), 5 and 10. \textbf{Pre-registration records} (repository commits, all before the corresponding data): P18 hypotheses \texttt{8b13dfa3} (2026-11-30); pause-duration test \texttt{18566c96} (2026-12-25); finite-size check \texttt{856e8c47} (2026-12-25); network-family check \texttt{8c5e06e9} (2026-12-26); out-of-sample SVMC test \texttt{494c8630} and analysis \texttt{2466acb2} (2026-12-26); retraction design, predictions and analysis \texttt{066f933a} (2026-12-27), raw data \texttt{8a4ff277}.

\textbf{Post hoc classical controls.} Protocol U at \(m\in\{2,5,10\}\), \(r_h=1\), \(H_\text{mis}=2\), \(\alpha\in\{0,0.1,\dots,0.5\}\), realisations 0--49 of the fine \(\alpha\) sweep. Update rules: most unstable first with lowest-index ties (the paper's rule); random sequential (a uniformly random unstable spin flips at each step); most unstable first with random tie-breaking; 5 dynamics seeds per instance for the random rules. Couplings: as generated; \(|J_{ij}|(1-2\alpha)\) (all friendly, matched mean); \(J_{ij}\,0.6/(1-2\alpha)\) (signed, mean fixed at its \(\alpha=0.2\) value; \(\alpha\le0.4\)); \(J=0\). Local-stability predictor \(P_1\): share of \(\Delta M_\text{peak}\) carried by spins with \(s_i(r_hh_i+\sum_jJ_{ij}s_j)\ge0\) in the peak state. Hidden rearrangement from the original protocol-U data (\texttt{referee\_controls.py}).

\textbf{Continued-influence protocols (P18).} Protocols, hypotheses C1--C6 and decision rules were recorded and committed before any data were generated (repository directory \texttt{p18\_continued\_influence/}). Instances: the generator of the companion papers \cite{ref8,ref9}, \(N=90\), fresh seeds from \texttt{numpy} \texttt{SeedSequence}; protocol S uses the Stage 2 hardware instances. Dynamics: zero-temperature single-spin flips, the most unstable spin first, ties broken by the lowest index among spins within \(10^{-9}\) of the largest instability. Uniform-field sweeps are event-driven and exact (the next threshold among spins that can flip in the sweep direction); sweeps in \(g\) use steps of 1/400 with full relaxation at each step. Protocol U: misinformation \(0\to H_\text{mis}\to0\); correction lowered until \(M\le M_0\) (cap \(H=-12\)), then released to 0. \(P\) is computed when \(\Delta M_\text{peak}\ge4/N\). Retention (C5) is recorded at \(\alpha=0.2\), \(r_h=1\), \(H_\text{mis}=2\). Protocol T: random-sequential Metropolis, \(T\in\{0.1,0.2,0.3\}\), measured at 1--2000 sweeps against a control started from the original population with independent random numbers; 20 realisations \(\times\) 2 runs. Protocol S: \(g:+1\to-g_\text{mis}\to0\), control \(+1\to0\), correction scan in \(g\in(0,1]\). Hardware comparison: follow-up part F2, ungauged, \(q_h\) interpolated linearly in \(g\); zero-temperature up and down branches start from the reversed and aligned leans relaxed at \(g=\mp1\). Finite-size check: protocol U unchanged, \(N\in\{60,90,150,300\}\), the grid given in \S\ref{results-cie}; \(N=90\) uses the original seeds and reproduces the original data in all 810 realisations, the other sizes fresh seeds. The dynamics are deterministic, but at near-degenerate thresholds the trajectory is sensitive to the last digit of floating-point sums: with \texttt{numpy} 1.26.4 instead of the pinned 2.0.2, 22 of the 810 realisations follow a different trajectory, with no change in the cell means at the precision reported. Network-family check: \(N=90\), seeds as in protocol U; for each seed the original instance is built first, and the new graph (random-regular with degree \(\mathrm{round}(2E/N)\), \(G(N,E)\), or the configuration model on the original degree sequence with self-loops and multi-edges removed) replaces its edges, with the bond signs drawn on the new edges with the same \(\alpha\) and the convictions unchanged (the generator of the companion paper's revision \cite{ref9}); the original family through the same code reproduces the original data in all 810 realisations. Fine \(\alpha\) grid: \(\alpha=0,0.025,\dots,0.5\), \(m\in\{2,5,10\}\), \(r_h\in\{0.5,1\}\), 50 realisations with the protocol-U seeds; linear, exponential and logistic forms fitted with weights \(1/\mathrm{s.e.}^2\); spanning avalanche as in \S\ref{results-3-1}. Collapse test: cell means of \(P\) at \(H_\text{mis}=2\) (141 cells, four families), logistic-polynomial models in one or two ratios and a 5-nearest-neighbour regression, leave-one-family-out and leave-one-density-out cross-validation; the threshold (1.5 times the median standard error of a cell) was set before the first run.

\textbf{Statistics.} Loop area per realisation: \(\int|M_\downarrow(r_h) - M_\uparrow(r_h)|\,dr_h\) with \(r_h=g\,R_\text{max}\) (the instance's own \(R_\text{max}\)), on a common 60-point grid in \(g\) with linear interpolation per branch. The noise floor is \((2\sigma/\sqrt\pi)\cdot2R_\text{max}\), with \(\sigma\) the per-point scatter, estimated as \(1.4826\,\mathrm{MAD}/\sqrt{1.5}\) of the second differences \(M_i-(M_{i-1}+M_{i+1})/2\) along each branch. The excess over the floor is tested with a one-sided Wilcoxon signed-rank test. Between-density comparisons use unpaired Mann--Whitney U (different networks at different densities). All confidence intervals are 2.5--97.5th percentile bootstrap intervals over realisations (4,000 resamples). In the follow-up the noise floor is measured as \(\int|M_{\uparrow,1}-M_{\uparrow,2}|\,dr_h\) and gauged and ungauged runs are compared with paired Wilcoxon tests.

\textbf{Data and code availability.} The data and code that support the findings of this study, including the raw quantum-annealer results, the classical reference data, the scripts used to generate the instances, run the experiments and simulations and produce the figures, are available from the author upon reasonable request. They will be made publicly available upon acceptance of the manuscript for publication in a journal.

\begin{acknowledgments}
Access to D-Wave Leap, including the QPU time on \texttt{Advantage2\_system1} used for all hardware experiments, was supported by Florida Atlantic University.
\end{acknowledgments}

\clearpage
\onecolumngrid
\begin{center}{\large\bfseries Supplemental Material for ``The Hidden Memory of Misinformation: Classical Dynamics and Quantum Annealing of Disordered Ising Networks''}\end{center}
\twocolumngrid
\setcounter{section}{0}\setcounter{figure}{0}\setcounter{table}{0}\setcounter{equation}{0}
\renewcommand{\thesection}{S\arabic{section}}\renewcommand{\thefigure}{S\arabic{figure}}\renewcommand{\thetable}{S\arabic{table}}\renewcommand{\theequation}{S\arabic{equation}}

Reference numbers in brackets refer to the bibliography of the main text.

\section{Feasibility pilot and protocol development}\label{sm-feasibility}

Before the main hardware runs, a feasibility pilot (under 5~s of QPU access) tested the \texttt{h\_gain\_schedule} mechanism at this model's field scale on \texttt{Advantage2\_system1}. Chain-break fractions were \(\leq0.5\%\), and the magnetisation followed the gain ramp in the expected direction. An initial, simpler design did not match the protocol of Ref.~[3], which sweeps the field at a fixed, paused point of the anneal. It was replaced by a design combining \texttt{anneal\_schedule} (pausing the anneal at a chosen point \(s_\text{hold}\)) with \texttt{h\_gain\_schedule} (ramping the gain only during that pause), which ran at all three hold points tested (\(s_\text{hold}\in\{0.3,0.5,0.7\}\); chain breaks 0.1--2.1\%).

\section{Stage 1: exploration of the pause point and pause duration}\label{sm-stage1}

\textbf{Design.} Stage 1 (October 2026) ran every density at every setting \((s_\text{hold},\text{pause})\) with \(s_\text{hold}\in\{0.3,0.5,0.7\}\) and pauses of 20 and 100~\(\mu\)s: 3 realisations per density and setting, both branches, 30 points per branch, 500 reads per point, 3,240 submissions in all, with the B1 protocol of the main text's Methods. For each density it selected the setting with the largest mean loop area, subject to chain breaks \(\leq5\%\). The selected settings, used in Stage 2, were \(s_\text{hold}=0.7\), 20~\(\mu\)s at \(m=2\); 0.5, 100~\(\mu\)s at \(m=5\); and 0.3, 100~\(\mu\)s at \(m=10\).

\begin{table*}[tp]
\caption{Stage 1 loop areas on the matched \(r_h\) axis (mean of 3 realisations), excess over the per-realisation noise floor, ratio to the zero-temperature avalanche loop area on the same axis, and mean chain-break fraction.}
\begin{adjustbox}{max width=\linewidth}
\begin{tabular}{rrrrrrrr}
\toprule
\(s_\text{hold}\) & pause (\(\mu\)s) & \(m\) & \(n\) & area \(A\) & excess over floor & hw / zero-\(T\) & chain breaks (\%) \\
\midrule
0.3 & 100 & 2 & 3 & 0.09 & 0.07 & 0.12 & 0.4 \\
0.3 & 100 & 5 & 3 & 2.87 & 2.81 & 1.28 & 0.1 \\
0.3 & 100 & 10 & 3 & 2.98 & 2.91 & 0.79 & 0.1 \\
0.3 & 20 & 2 & 3 & 0.13 & 0.11 & 0.17 & 0.4 \\
0.3 & 20 & 5 & 3 & 3.07 & 3.01 & 1.37 & 0.2 \\
0.3 & 20 & 10 & 3 & 2.71 & 2.64 & 0.72 & 0.1 \\
0.5 & 100 & 2 & 3 & 0.46 & 0.43 & 0.60 & 0.4 \\
0.5 & 100 & 5 & 3 & 3.15 & 3.11 & 1.40 & 0.7 \\
0.5 & 100 & 10 & 3 & 2.28 & 2.25 & 0.60 & 0.6 \\
0.5 & 20 & 2 & 3 & 0.51 & 0.47 & 0.66 & 0.5 \\
0.5 & 20 & 5 & 3 & 2.95 & 2.91 & 1.32 & 0.9 \\
0.5 & 20 & 10 & 3 & 2.19 & 2.15 & 0.58 & 0.7 \\
0.7 & 100 & 2 & 3 & 1.35 & 1.32 & 1.76 & 1.3 \\
0.7 & 100 & 5 & 3 & 2.27 & 2.24 & 1.01 & 1.6 \\
0.7 & 100 & 10 & 3 & 2.04 & 2.02 & 0.54 & 0.8 \\
0.7 & 20 & 2 & 3 & 1.48 & 1.45 & 1.93 & 1.2 \\
0.7 & 20 & 5 & 3 & 2.19 & 2.17 & 0.98 & 1.5 \\
0.7 & 20 & 10 & 3 & 2.03 & 2.01 & 0.54 & 0.6 \\
\bottomrule
\end{tabular}
\end{adjustbox}
\label{tab:stage1}
\end{table*}

\textbf{What Stage 1 shows.} At \(m=5\) and 10 the loop area changes little with the setting: the hardware/zero-temperature ratio is 0.98--1.41 at \(m=5\) and 0.54--0.79 at \(m=10\) across the six settings. At \(m=2\) it is set mainly by the pause point, from 0.12 at \(s_\text{hold}=0.3\) to 1.93 at \(s_\text{hold}=0.7\). The density ordering \(m=2<m=5<m=10\) holds at only one of the six settings (\(s_\text{hold}=0.3\), 100~\(\mu\)s); at the others \(m=5\) has the largest loop. Pause duration (20 or 100~\(\mu\)s) changes the area by at most 0.3. Chain breaks stay below 2\% everywhere, so the chain-break constraint never bound.

\textbf{Selection effect.} Each density's Stage 2 setting is its best Stage 1 setting out of six, chosen on three realisations, so its Stage 1 area is biased upwards. The Stage 2 areas at the selected settings (\(n=30\)) are indeed lower: 1.08, 1.90 and 3.47 at \(m=2\), 5 and 10, against 1.48, 3.15 and 2.98 in Stage 1 (at \(m=10\) Stage 2 is higher). For this reason the main text's unbiased comparison across densities is the follow-up at one common setting (\(s_\text{hold}=0.5\), 20~\(\mu\)s; main text, Table~II). Table~\ref{tab:stage1} is generated by \texttt{p07\_hysteresis/stage1\_table\_sm.py}.

\section{Post hoc controls}\label{sm-controls}

These figures accompany the post hoc classical controls and hardware checks (main text, Secs.~III E and III I; scripts \texttt{p18\_continued\_influence/referee\_controls.py}, \texttt{p07\_hysteresis/referee\_hw\_checks.py}, \texttt{p18\_continued\_influence/plot\_referee\_sm.py}). All are post hoc and descriptive.

\begin{figure*}[tp]
\includegraphics[width=\linewidth]{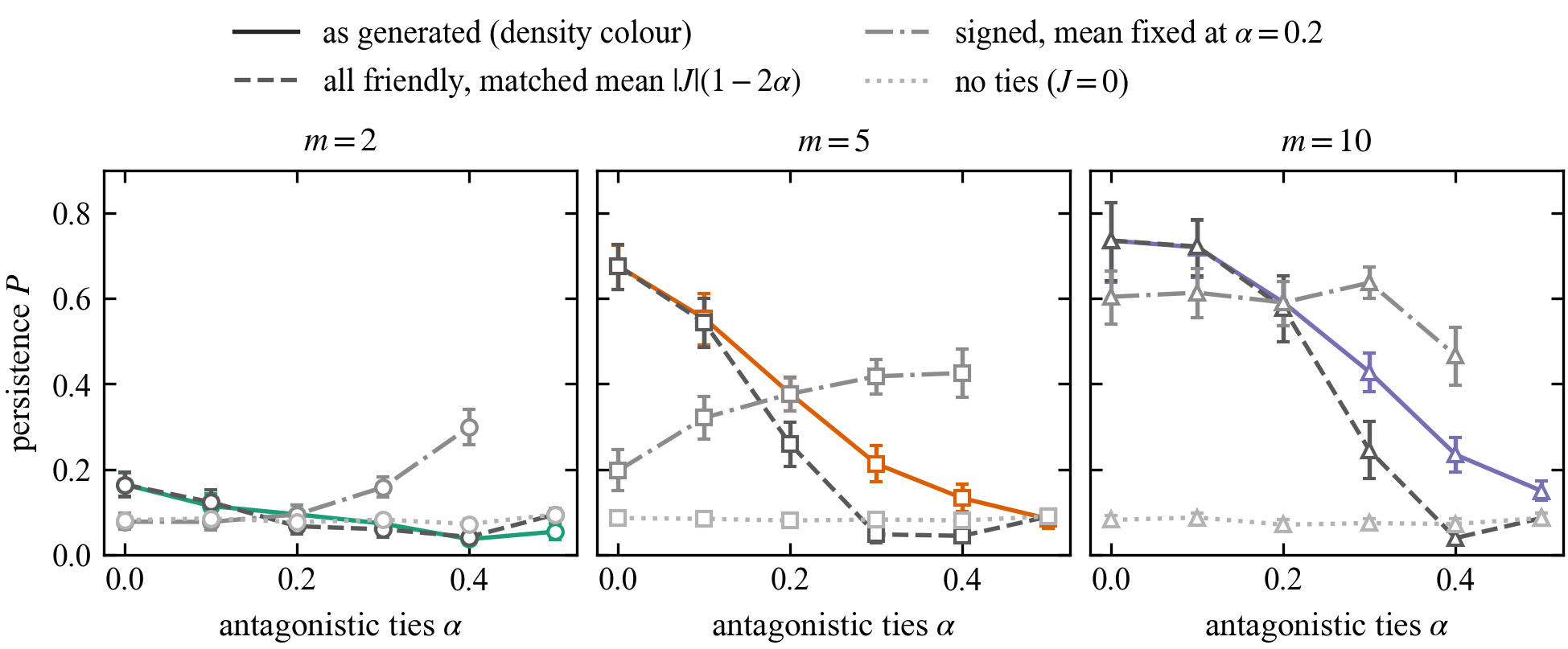}
\caption{Persistence \(P\) against the fraction of antagonistic ties \(\alpha\) (protocol U, \(r_h=1\), \(H_\text{mis}=2\), 50 realisations per point, bootstrap 95\% CIs). Solid, couplings as generated; dashed, every tie friendly with magnitude \(|J_{ij}|(1-2\alpha)\), so the mean coupling matches the full model without frustration; dash-dotted, signed couplings rescaled by \(0.6/(1-2\alpha)\), so the mean coupling stays at its \(\alpha=0.2\) value (\(\alpha\le0.4\)); dotted, no ties. The no-tie floor (0.07--0.09) comes from voters with \(h_i=0\).}
\label{fig:S1}
\end{figure*}

\begin{figure}[t]
\includegraphics[width=\linewidth]{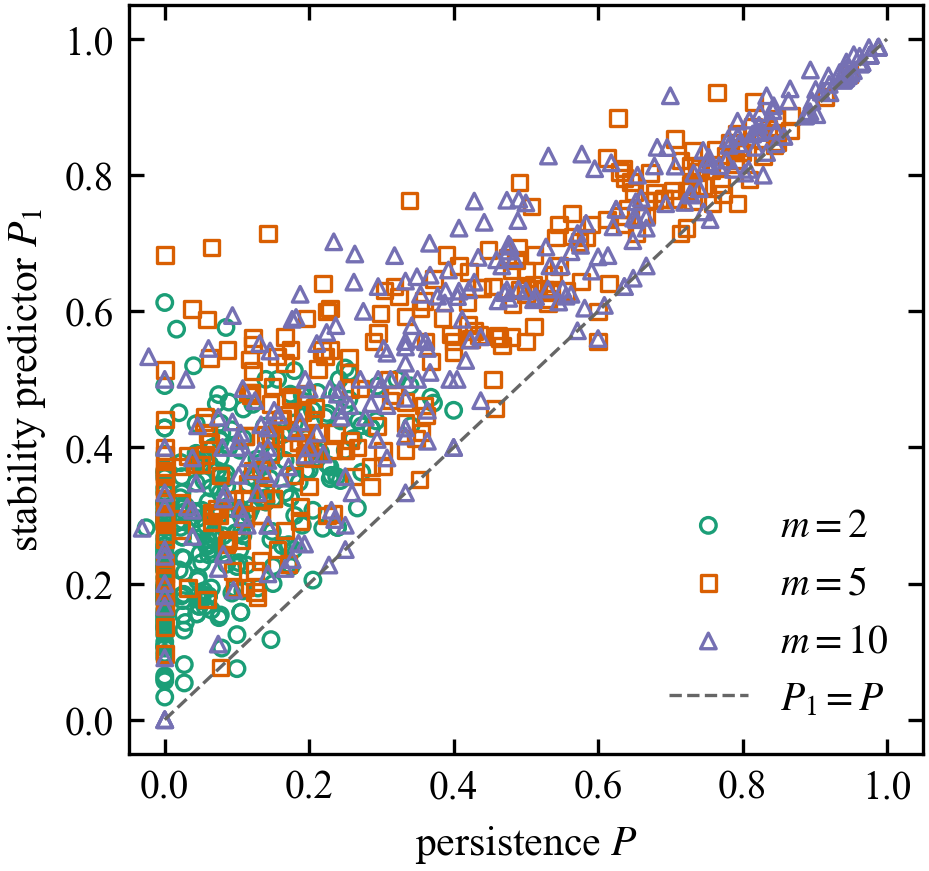}
\caption{Local-stability predictor \(P_1\) (share of the peak shift carried by voters with a non-negative zero-field stability margin in the peak state) against the persistence \(P\), one point per realisation (900 realisations, 18 cells of Fig.~S1, full model). Dashed, \(P_1=P\). Correlation 0.91 across realisations.}
\label{fig:S2}
\end{figure}

\begin{figure*}[tp]
\includegraphics[width=\linewidth]{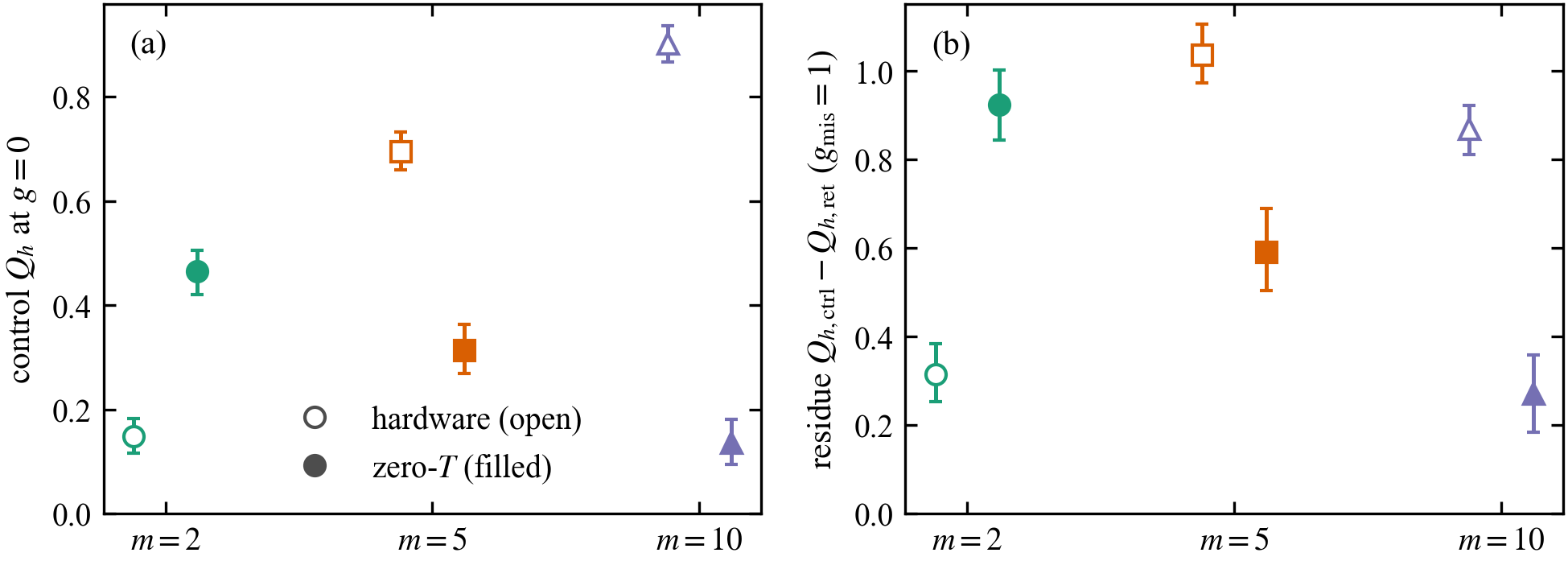}
\caption{Field-weighted alignment \(Q_h=N^{-1}\sum_ih_is_i\) in the hardware retraction experiment (open symbols; mean spin vectors, 30 instances per density, instance-bootstrap 95\% CIs) and in zero-temperature protocol S on the same instances (filled). (a) Control at \(g=0\). (b) Residue after a full reversal and retraction, \(Q_{h,\text{ctrl}}-Q_{h,\text{ret}}\) at \(g_\text{mis}=1\).}
\label{fig:S3}
\end{figure*}

\end{document}